\pdfoutput=1  
\documentclass[aps,pra,reprint,amsmath,amssymb,a4paper,nofootinbib,floatfix]{revtex4-2}

\usepackage[T1]{fontenc}
\usepackage[utf8]{inputenc}
\usepackage{lmodern}
\usepackage{microtype}
\usepackage{amsthm,mathtools}
\usepackage{array}
\usepackage{enumitem}
\usepackage{xcolor}
\usepackage{graphicx}
\usepackage{tikz}
\usetikzlibrary{arrows.meta,positioning,calc}
\usepackage{pgfplots}
\usepgfplotslibrary{groupplots}
\pgfplotsset{compat=1.16}
\pgfplotstableread{
q           optrare     optother    eqrare      eqother     costopt     costprop    costeq
5.00000e-01 2.62709e-03 2.62709e-03 2.62709e-03 2.62709e-03 1.53064e+04 1.53064e+04 1.53064e+04
4.45625e-01 2.61036e-03 2.61120e-03 2.34139e-03 2.62709e-03 1.54938e+04 1.54938e+04 1.55046e+04
3.97164e-01 2.59183e-03 2.59360e-03 2.08677e-03 2.62709e-03 1.57057e+04 1.57057e+04 1.57540e+04
3.53973e-01 2.57136e-03 2.57413e-03 1.85984e-03 2.62709e-03 1.59454e+04 1.59454e+04 1.60681e+04
3.15479e-01 2.54877e-03 2.55264e-03 1.65758e-03 2.62709e-03 1.62167e+04 1.62167e+04 1.64635e+04
2.81171e-01 2.52389e-03 2.52894e-03 1.47732e-03 2.62709e-03 1.65244e+04 1.65244e+04 1.69612e+04
2.50594e-01 2.49654e-03 2.50287e-03 1.31666e-03 2.62709e-03 1.68734e+04 1.68734e+04 1.75879e+04
2.23342e-01 2.46655e-03 2.47426e-03 1.17348e-03 2.62709e-03 1.72700e+04 1.72700e+04 1.83768e+04
1.99054e-01 2.43374e-03 2.44292e-03 1.04586e-03 2.62709e-03 1.77213e+04 1.77213e+04 1.93699e+04
1.77407e-01 2.39795e-03 2.40870e-03 9.32126e-04 2.62709e-03 1.82354e+04 1.82354e+04 2.06202e+04
1.58114e-01 2.35902e-03 2.37142e-03 8.30758e-04 2.62709e-03 1.88221e+04 1.88221e+04 2.21943e+04
1.40919e-01 2.31682e-03 2.33095e-03 7.40414e-04 2.62709e-03 1.94929e+04 1.94929e+04 2.41759e+04
1.25594e-01 2.27122e-03 2.28715e-03 6.59894e-04 2.62709e-03 2.02611e+04 2.02611e+04 2.66706e+04
1.11936e-01 2.22214e-03 2.23994e-03 5.88132e-04 2.62709e-03 2.11428e+04 2.11428e+04 2.98112e+04
9.97631e-02 2.16954e-03 2.18924e-03 5.24173e-04 2.62709e-03 2.21569e+04 2.21569e+04 3.37651e+04
8.89140e-02 2.11340e-03 2.13502e-03 4.67169e-04 2.62709e-03 2.33260e+04 2.33260e+04 3.87427e+04
7.92447e-02 2.05377e-03 2.07730e-03 4.16365e-04 2.62709e-03 2.46771e+04 2.46771e+04 4.50091e+04
7.06269e-02 1.99074e-03 2.01616e-03 3.71086e-04 2.62709e-03 2.62427e+04 2.62427e+04 5.28980e+04
6.29463e-02 1.92447e-03 1.95171e-03 3.30731e-04 2.62709e-03 2.80618e+04 2.80618e+04 6.28296e+04
5.61009e-02 1.85517e-03 1.88415e-03 2.94764e-04 2.62709e-03 3.01814e+04 3.01814e+04 7.53327e+04
5.00000e-02 1.78312e-03 1.81372e-03 2.62709e-04 2.62709e-03 3.26588e+04 3.26588e+04 9.10732e+04
4.45625e-02 1.70866e-03 1.74073e-03 2.34139e-04 2.62709e-03 3.55632e+04 3.55632e+04 1.10889e+05
3.97164e-02 1.63219e-03 1.66554e-03 2.08677e-04 2.62709e-03 3.89790e+04 3.89791e+04 1.35836e+05
3.53973e-02 1.55414e-03 1.58857e-03 1.85984e-04 2.62709e-03 4.30096e+04 4.30096e+04 1.67243e+05
3.15479e-02 1.47501e-03 1.51028e-03 1.65758e-04 2.62709e-03 4.77811e+04 4.77811e+04 2.06781e+05
2.81171e-02 1.39530e-03 1.43116e-03 1.47732e-04 2.62709e-03 5.34485e+04 5.34486e+04 2.56557e+05
2.50594e-02 1.31554e-03 1.35173e-03 1.31666e-04 2.62709e-03 6.02027e+04 6.02027e+04 3.19221e+05
2.23342e-02 1.23625e-03 1.27252e-03 1.17348e-04 2.62709e-03 6.82785e+04 6.82785e+04 3.98110e+05
1.99054e-02 1.15795e-03 1.19402e-03 1.04586e-04 2.62709e-03 7.79662e+04 7.79663e+04 4.97426e+05
1.77407e-02 1.08112e-03 1.11676e-03 9.32126e-05 2.62709e-03 8.96248e+04 8.96250e+04 6.22457e+05
1.58114e-02 1.00623e-03 1.04118e-03 8.30758e-05 2.62709e-03 1.03699e+05 1.03700e+05 7.79862e+05
1.40919e-02 9.33657e-04 9.67716e-04 7.40414e-05 2.62709e-03 1.20742e+05 1.20742e+05 9.78023e+05
1.25594e-02 8.63768e-04 8.96741e-04 6.59894e-05 2.62709e-03 1.41439e+05 1.41439e+05 1.22749e+06
1.11936e-02 7.96848e-04 8.28572e-04 5.88132e-05 2.62709e-03 1.66644e+05 1.66644e+05 1.54156e+06
1.00000e-02 7.34403e-04 7.64775e-04 5.25417e-05 2.62709e-03 1.96722e+05 1.96722e+05 1.92784e+06
8.89140e-03 6.72763e-04 7.01620e-04 4.67169e-05 2.62709e-03 2.35095e+05 2.35095e+05 2.43470e+06
7.92447e-03 6.15874e-04 6.43172e-04 4.16365e-05 2.62709e-03 2.81323e+05 2.81323e+05 3.06134e+06
7.06269e-03 5.62507e-04 5.88202e-04 3.71086e-05 2.62709e-03 3.38173e+05 3.38174e+05 3.85023e+06
6.29463e-03 5.12666e-04 5.36738e-04 3.30731e-05 2.62709e-03 4.08232e+05 4.08233e+05 4.84339e+06
5.61009e-03 4.66310e-04 4.88762e-04 2.94764e-05 2.62709e-03 4.94734e+05 4.94735e+05 6.09370e+06
5.00000e-03 4.23360e-04 4.44216e-04 2.62709e-05 2.62709e-03 6.01731e+05 6.01733e+05 7.66775e+06
}\tolerancedata
\definecolor{tolblue}{HTML}{2A78D6}
\definecolor{tolorange}{HTML}{EB6834}
\definecolor{tolaqua}{HTML}{1BAF7A}
\definecolor{tolgrid}{HTML}{E3E2DE}
\definecolor{tolaxis}{HTML}{8A8984}
\definecolor{tolink}{HTML}{3A3A38}
\definecolor{linkblue}{HTML}{1A4F9C}
\definecolor{figink}{HTML}{1E1E1C}
\usepackage[colorlinks=true,linkcolor=linkblue,citecolor=linkblue,urlcolor=linkblue]{hyperref}
\hypersetup{pdftitle={Classical checkpoints in quantum reasoning: tight bounds on restart cost and reliability},
            pdfauthor={Andrea Gasparini, Diego Iacopetta},
            pdfkeywords={quantum reasoning, classical checkpoint, mid-circuit measurement, reset, repeat-until-success, heralded failure, selection bias, error budget, quantum walk, welded tree, query complexity}}

\theoremstyle{plain}
\newtheorem{theorem}{Theorem}
\newtheorem{proposition}{Proposition}
\newtheorem{lemma}{Lemma}
\newtheorem{corollary}{Corollary}
\newtheorem{knownthm}{Theorem}

\theoremstyle{definition}
\newtheorem{definition}{Definition}
\newtheorem{example}{Example}
\newtheorem{remark}{Remark}
\newenvironment{exampleremark}[1]{%
  \par\addvspace{\topsep}\noindent
  \refstepcounter{example}\label{ex:\theexample}\refstepcounter{remark}\label{rem:\theremark}%
  \textbf{Example~\theexample{} and Remark~\theremark} (#1)\textbf{.}\hspace{0.5em}\ignorespaces}%
 {\par\addvspace{\topsep}}

\setlist[itemize]{leftmargin=*,topsep=3pt,itemsep=1pt,parsep=0pt}
\setlist[enumerate]{leftmargin=*,topsep=3pt,itemsep=1pt,parsep=0pt}
\begin{document}

\title{Classical checkpoints in quantum reasoning:\texorpdfstring{\\}{ }tight bounds on restart cost and reliability}
\author{Andrea Gasparini}
\author{Diego Iacopetta}
\affiliation{Query Machines B.V., Delft, The Netherlands}
\date{4 December 2026}

\begin{abstract}
Reasoning in several steps depends on the ability to reuse an intermediate conclusion. A lemma, once proved, serves as a premise in later deductions without its proof being repeated. Reasoning systems designed to run on quantum hardware need the same ability. Such systems are of interest because interference among computational paths allows a quantum device to establish some conclusions with exponentially fewer queries than any classical algorithm needs. A key challenge is to reuse conclusions on a quantum device, where each step can fail, without repeating earlier steps after a failure. Here we propose to use the classical outcome of a measurement as a checkpoint whenever it suffices to prepare the next step. The qubits can then be measured and reset after every step, and a failed step can be repeated on its own. Such a classical checkpoint can be imperfect even if every reported conclusion passes verification: a device that detects one valid conclusion less often than another passes the corresponding premise to later steps less often. We prove tight bounds on the expected number of attempts and on the resulting change in the distribution of complete inference histories, in terms of the error in the observable outcome of a single attempt. From these bounds we derive how to allocate precision across steps for a prescribed final reliability. Finally, we construct a chain of welded-tree searches that retains an exponential quantum-classical query separation although every search ends with a checkpoint. There, exact verification preserves every accepted premise despite errors in the quantum walk, and the chain inherits the oracle-relative classical query hardness of a single tree. Our results identify the resources that such reasoning requires on a quantum device: the qubits and the coherence time of the most demanding step, and an accuracy that can be measured on single attempts.
\end{abstract}

\maketitle

\section{Introduction}\label{sec:1}

\begin{figure*}
\centering
\begin{tikzpicture}[
  line join=round,
  every node/.style={font=\footnotesize},
  qwire/.style={line width=0.55pt, draw=figink},
  cwire/.style={double, double distance=1.2pt, line width=0.45pt, draw=figink},
  cflow/.style={cwire, -{Stealth[length=4.6pt,width=5.2pt]}},
  gate/.style={draw=figink, fill=white, line width=0.55pt, minimum height=0.60cm, inner xsep=5pt, align=center},
  round/.style={fill=black!5, draw=black!22, line width=0.4pt, rounded corners=1.5pt},
  note/.style={font=\scriptsize, text=black!75, inner sep=1.5pt},
  plabel/.style={font=\small, anchor=north west, inner sep=0pt},
  tv/.style={circle, fill=figink, inner sep=0pt, minimum size=2.6pt},
  root/.style={circle, fill=figink, inner sep=0pt, minimum size=4.2pt},
  colstate/.style={circle, draw=figink, fill=white, line width=0.5pt, inner sep=0pt, minimum size=3.6pt}]

\node[plabel] at (0,1.52) {(a)};
\foreach \xa/\xb/\tt in {1.25/7.70/t, 8.70/15.15/{t+1}} {
  \draw[round] (\xa,-0.56) rectangle (\xb,1.12);
  \node[anchor=north west, inner sep=3pt] at (\xa,1.12) {round $\tt$};
  \node[anchor=north east, inner sep=3pt, note] at (\xb,1.10) {repeated after a heralded failure $\bot$};
}
\draw[cwire] (0.15,-1.18) -- (16.25,-1.18);
\node[anchor=south, inner sep=2.5pt] at (0.70,-1.18) {$c_{t-1}$};
\node[anchor=south, inner sep=2.5pt] at (8.20,-1.18) {$c_t$};
\node[anchor=south, inner sep=2.5pt] at (15.72,-1.18) {$c_{t+1}$};
\node[gate] (P1) at (2.95,0.08) {reset, prepare\\$\rho_t(c_{t-1})$};
\node[gate, minimum width=0.95cm] (U1) at (5.25,0.08) {$U_t$};
\node[gate, minimum width=0.80cm] (M1) at (6.85,0.08) {};
\draw[qwire] (P1.east) -- (U1.west) (U1.east) -- (M1.west);
\draw[qwire] ($(P1.east)!0.5!(U1.west)+(-0.07,-0.11)$) -- ++(0.14,0.22);
\node[gate] (P2) at (10.40,0.08) {reset, prepare\\$\rho_{t+1}(c_t)$};
\node[gate, minimum width=0.95cm] (U2) at (12.70,0.08) {$U_{t+1}$};
\node[gate, minimum width=0.80cm] (M2) at (14.30,0.08) {};
\draw[qwire] (P2.east) -- (U2.west) (U2.east) -- (M2.west);
\draw[qwire] ($(P2.east)!0.5!(U2.west)+(-0.07,-0.11)$) -- ++(0.14,0.22);
\foreach \m in {M1,M2} {
  \draw[line width=0.5pt, draw=figink] ($(\m.center)+(-0.21,-0.12)$) arc[start angle=160, end angle=20, radius=0.224];
  \draw[line width=0.5pt, draw=figink, -{Stealth[length=2.4pt,width=2.4pt]}] ($(\m.center)+(0,-0.16)$) -- ++(0.16,0.32);
}
\foreach \p/\m in {P1/M1, P2/M2} {
  \draw[cwire] (\p.south) -- (\p.south |- 0,-1.18);
  \fill[figink] (\p.south |- 0,-1.18) circle (1.9pt);
  \draw[cflow] (\m.south) -- ($(\m.south |- 0,-1.18)+(0,0.03)$);
  \node[anchor=north, note] at (\m.south |- 0,-1.29) {classical checkpoint};
}
\node at (0.62,0.08) {$\cdots$};
\node at (15.75,0.08) {$\cdots$};

\node[plabel] at (0,-2.05) {(b)};
\begin{scope}[shift={(1.72cm,-3.92cm)}]
\def\dy{0.30}
\def\dx{0.60}
\def\gap{1.90}
\foreach \i in {0,...,7} {
  \coordinate (L3\i) at ({3*\dx},{(\i-3.5)*\dy});
  \coordinate (R3\i) at ({3*\dx+\gap},{(\i-3.5)*\dy});
}
\foreach \i in {0,...,3} {
  \coordinate (L2\i) at ({2*\dx},{(2*\i-3)*\dy});
  \coordinate (R2\i) at ({4*\dx+\gap},{(2*\i-3)*\dy});
}
\foreach \i in {0,1} {
  \coordinate (L1\i) at ({\dx},{(4*\i-2)*\dy});
  \coordinate (R1\i) at ({5*\dx+\gap},{(4*\i-2)*\dy});
}
\coordinate (L00) at (0,0);
\coordinate (R00) at ({6*\dx+\gap},0);
\draw[line width=0.4pt, draw=black!45]
  (L30)--(R32)--(L33)--(R30)--(L35)--(R31)--(L31)--(R36)--(L37)--(R34)--(L32)--(R37)--(L36)--(R33)--(L34)--(R35)--cycle;
\foreach \s in {L,R} {
  \draw[line width=0.55pt, draw=figink] (\s00)--(\s10) (\s00)--(\s11);
  \foreach \i/\a/\b in {0/0/1,1/2/3} \draw[line width=0.55pt, draw=figink] (\s1\i)--(\s2\a) (\s1\i)--(\s2\b);
  \foreach \i/\a/\b in {0/0/1,1/2/3,2/4/5,3/6/7} \draw[line width=0.55pt, draw=figink] (\s2\i)--(\s3\a) (\s2\i)--(\s3\b);
}
\foreach \s in {L,R} {
  \foreach \i in {0,...,7} \node[tv] at (\s3\i) {};
  \foreach \i in {0,...,3} \node[tv] at (\s2\i) {};
  \foreach \i in {0,1} \node[tv] at (\s1\i) {};
  \node[root] at (\s00) {};
}
\node[anchor=east, inner sep=4pt, font=\scriptsize] at (L00) {\textsc{entrance}};
\node[anchor=west, inner sep=4pt, font=\scriptsize] at (R00) {\textsc{exit}};
\node[note, anchor=south] at ({3*\dx+0.5*\gap},{3.5*\dy+0.08}) {weld};
\begin{scope}[shift={(0,-1.62cm)}]
\foreach \k/\x in {0/0, 1/{\dx}, 2/{2*\dx}, 3/{3*\dx}, 4/{3*\dx+\gap}, 5/{4*\dx+\gap}, 6/{5*\dx+\gap}, 7/{6*\dx+\gap}} \coordinate (C\k) at (\x,0);
\draw[line width=0.55pt, draw=figink] (C0)--(C7);
\foreach \k in {0,...,7} \node[colstate] at (C\k) {};
\foreach \a/\b in {0/1,1/2,2/3,4/5,5/6,6/7} \node[note, anchor=south] at ($(C\a)!0.5!(C\b)$) {$\sqrt2$};
\node[note, anchor=south] at ($(C3)!0.5!(C4)$) {$2$};
\node[note, anchor=north] at ($(C3)!0.5!(C4)+(0,-0.10)$) {$2n+2$ column states};
\end{scope}
\end{scope}

\node[plabel] at (8.40,-2.05) {(c)};
\begin{scope}[shift={(8.42cm,-3.92cm)}]
\def\mx{0.27}
\def\my{0.125}
\def\mg{0.50}
\foreach \x/\lab in {1.30/1, 3.60/2, 6.80/T} {
  \begin{scope}[shift={({\x-2*\mx-0.5*\mg},0)}]
    \coordinate (a0) at (0,0);
    \coordinate (b0) at ({4*\mx+\mg},0);
    \foreach \i in {0,1} {
      \coordinate (a1\i) at ({\mx},{(4*\i-2)*\my});
      \coordinate (b1\i) at ({3*\mx+\mg},{(4*\i-2)*\my});
    }
    \foreach \i in {0,...,3} {
      \coordinate (a2\i) at ({2*\mx},{(2*\i-3)*\my});
      \coordinate (b2\i) at ({2*\mx+\mg},{(2*\i-3)*\my});
    }
    \draw[line width=0.35pt, draw=black!45] (a20)--(b21)--(a22)--(b20)--(a23)--(b23)--(a21)--(b22)--cycle;
    \foreach \s in {a,b} {
      \draw[line width=0.5pt, draw=figink] (\s0)--(\s10) (\s0)--(\s11) (\s10)--(\s20) (\s10)--(\s21) (\s11)--(\s22) (\s11)--(\s23);
      \foreach \i in {0,...,3} \node[tv, minimum size=1.9pt] at (\s2\i) {};
      \foreach \i in {0,1} \node[tv, minimum size=1.9pt] at (\s1\i) {};
      \node[root, minimum size=3.6pt] at (\s0) {};
    }
    \node[anchor=south, inner sep=2pt] at ({2*\mx+0.5*\mg},0.50) {$G_{\lab}$};
    \node[note, anchor=north] at ({2*\mx+0.5*\mg},-0.54) {round $\lab$};
  \end{scope}
}
\draw[cflow] (-0.12,0) -- (0.40,0);
\node[anchor=south, inner sep=3pt] at (0.12,0) {$c_0$};
\draw[cflow] (2.20,0) -- (2.70,0);
\node[anchor=south, inner sep=3pt] at (2.43,0) {$c_1$};
\draw[cflow] (4.50,0) -- (4.96,0);
\node[anchor=south, inner sep=3pt] at (4.71,0) {$c_2$};
\node at (5.20,0) {$\cdots$};
\draw[cflow] (5.44,0) -- (5.90,0);
\node[anchor=south, inner sep=3pt] at (5.63,0) {$c_{T-1}$};
\draw[cflow] (7.70,0) -- (8.22,0);
\node[anchor=south, inner sep=3pt] at (7.94,0) {$c_T$};
\node[note, anchor=north] at (4.05,-1.22) {link query: \textsc{exit} of $G_t$ $\mapsto$ name of the \textsc{entrance} of $G_{t+1}$};
\end{scope}
\end{tikzpicture}
\caption{Reasoning with classical checkpoints. (a)~Two consecutive rounds. Single lines are qubits, and double lines carry classical information. Round $t$ resets the qubits, prepares the input state $\rho_t(c_{t-1})$ from its premise $c_{t-1}$, applies the unitary $U_t$ and measures. The outcome is either a heralded failure $\bot$, after which only this round is repeated, or the conclusion $c_t$, which is the premise of round $t+1$. No quantum state crosses a checkpoint, so that the same qubits serve every round. (b)~A welded tree of height $n=3$. A quantum walk that starts at the entrance stays in the span of the $2n+2$ column states, which form a line with couplings $\sqrt2$, and 2 at the weld. (c)~The chain of $T$ welded trees of Section~\ref{sec:5}. In round $t$ a quantum walk on $G_t$ proposes the exit, and a link query verifies the proposal and returns the name of the entrance of $G_{t+1}$, which is the conclusion $c_t$.}
\label{fig:1}
\end{figure*}
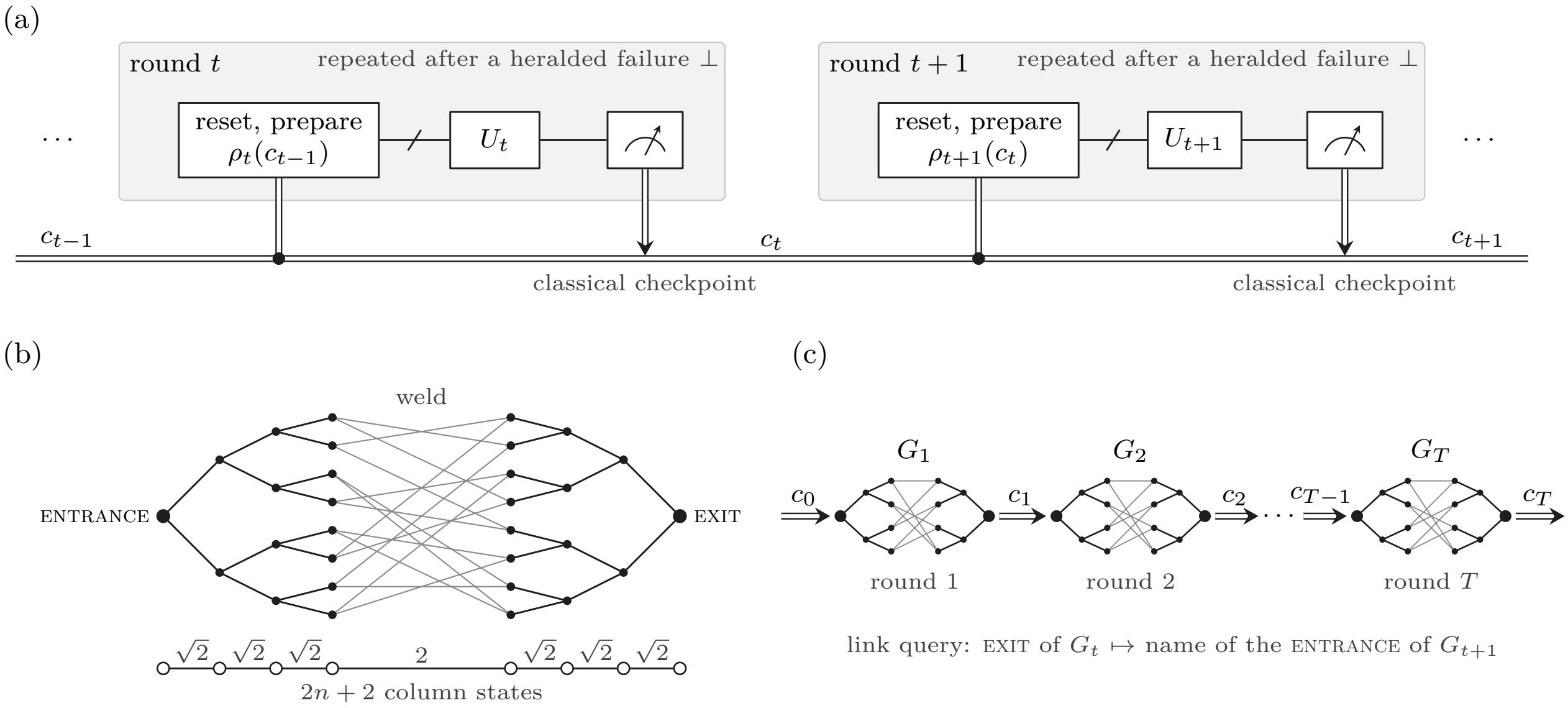

A long argument is built from intermediate conclusions. Once a lemma is proved, later deductions use it as a premise, and the argument that established it is not repeated. If a later deduction fails, the lemma still stands. On a quantum device, establishing a conclusion and using it can require different resources. Establishing it may require interference among computational paths, which for some problems leads to the solution with exponentially fewer queries than any classical algorithm needs~\cite{ccdfgs}. Using it in the next step may require only the classical outcome of a measurement. We study chains of steps for which this is the case (Figure~\ref{fig:1}(a)). Each step, which we call a round, prepares an input state from its premise, applies a unitary and ends with a measurement. The classical outcome either heralds a failure or is accepted as the conclusion of the round, and the conclusion suffices to prepare the next round. The measurement is then a classical checkpoint: the device resets the qubits and, after a heralded failure, repeats only the current round. We call each execution of a round an attempt.

Such a checkpoint can be imperfect in a way that verification does not reveal. Suppose that an ideal measurement returns either of two valid conclusions with probability $1/2$, and that a detector registers every occurrence of the first conclusion but misses half of the occurrences of the second, in which case a failure is heralded. Every reported conclusion is then valid. Nevertheless, the first is reported with probability $2/3$ and the second with probability $1/3$, and one reported conclusion takes $4/3$ attempts on average. If each conclusion is the premise of a different line of reasoning, the line that starts from the first conclusion is followed twice as often as the other. Verifying every step therefore leaves a problem open: a chain can be wrong in distribution although every conclusion in it passes verification. We call this effect selection bias. In this paper we determine how an error in a single attempt changes both the work required to complete a chain of inferences and the distribution of the conclusions reached along the way.

Our main result is a pair of tight bounds (Section~\ref{sec:3}). Suppose that every ideal attempt succeeds with probability at least $q$, and that the outcome distribution of every actual attempt, over the heralded failure and the conclusions, is within total variation distance $\eta<q$ of the ideal one for every history of the device. We call $\eta$ the single-attempt error, or attempt error for short. Then the expected number of attempts for $T$ rounds is at most $T/(q-\eta)$. Moreover, the joint distribution of all $T$ conclusions, which describes the complete inference history, is within total variation distance $1-(1-\eta/q)^T$ of the ideal one. We call this distance the total error. Theorem~\ref{thm:1} states the result for values that differ from round to round. Both bounds are tight: one device, which reports only valid conclusions and loses one of two valid conclusions selectively, attains them simultaneously. The factor $1/q$ arises because the conclusions are conditioned on success, for which we prove a tight bound on the normalized states (Lemma~\ref{lem:1}). The error that enters is that of the measurement outcome, which can be much smaller than the error of the prepared state.

Two further results build on these bounds. The first turns them into a design rule (Section~\ref{sec:4}). For a prescribed total error, the bounds determine which accuracies of the rounds are admissible, and the remaining freedom can be used to minimize the cost. In a twenty-round example, one round succeeds one fiftieth as often as each of the others. Its optimal attempt error is nevertheless only 4\% smaller than theirs, whereas equal shares of the error budget have 9.8 times the optimal guaranteed cost. The reason is that a rare success has two effects: it amplifies the error among the conclusions, and it makes every improvement of the circuit more expensive, because the improved circuit is executed again in every repeated attempt. For a power-law cost the two effects cancel to leading order in the target error (Proposition~\ref{prop:2}). The second result shows why such checkpoints are of interest for quantum computation (Section~\ref{sec:5}). In a chain of $T$ independent welded-tree problems~\cite{ccdfgs}, a quantum walk proposes the exit of the current tree, and a classical query verifies the proposal and returns the name of the entrance of the next tree (Figure~\ref{fig:1}(b) and~(c)). This verification is exact and accepts a single conclusion. Errors in the walk therefore increase the number of attempts and never change a premise. The algorithm resets and reuses the qubits of the walk in every round and uses $O(Tn^{10})$ expected queries for trees of height $n$, whereas every classical algorithm needs a number of queries that is exponential in $n$, for every $T$ (Theorem~\ref{thm:2}).

Our interest in this question comes from reasoning systems that are designed to run on quantum hardware. Several recent works describe the computation of a learning system as the evolution of a physical system, for example a Hamiltonian dynamics~\cite{chlu,lehami}, coupled conservative and dissipative fields~\cite{metriplector} or a network of coupled oscillators~\cite{horn}. In such a description the resources of a computation are those of the system that carries it out: its size, the time for which its state must be preserved, and the accuracy of its operations. We regard classical checkpoints as the simplest setting of a physical theory of the resources that reasoning requires on a quantum device. In this setting the qubits and the coherence time are those of the most demanding round, the expected cost is a sum over the rounds, and the reliability follows from measurements on single attempts. By comparison, a protocol that measures only at the end, verifies the final conclusion and restarts from the beginning after a failure completes the chain with probability $q^T$ per repetition if each of its $T$ steps succeeds with probability $q$, and it has to preserve a quantum state for the entire chain.

The results also have clear limits. In the welded-tree chain the oracle supplies each conclusion and its verification. We do not show how a reasoning system could find sufficient conclusions by itself, and we do not claim a quantum advantage for a practical reasoning task. Section~\ref{sec:6} summarizes numerical simulations of our statements, and Section~\ref{sec:7} discusses these limits and the open questions. Appendices~\ref{app:A} and~\ref{app:B} contain the proofs of Proposition~\ref{prop:2} and of Theorem~\ref{thm:2}, and Appendix~\ref{app:C} describes the numerical procedures.

\emph{Relation to earlier work.} The organization studied here is repeat-until-success~\cite{ps} applied to every round, with qubits that are measured, reset and used again~\cite{decross}. It is the quantum counterpart of checkpoint and restart in classical computing~\cite{young,daly}. The trade-off between restarting failed attempts and spending additional coherent resources has been analyzed for quantum automated learning~\cite{wl}. It is well known that conditioning on an event of probability $p$ can enlarge a distance by a factor of order $1/p$. Standard bounds for classical distributions and for classical-quantum states carry the factor $2/p$~\cite[Fact~A.18]{hr},~\cite[Lemma~G.1]{md}, and the same inverse dependence appears in the learning of quantum states from finitely many measurements~\cite{mpjm}. Related distances have been studied for postselected computations and for trace-decreasing quantum operations~\cite{gavorova,shiwaks}. In state preparation, the probability of a heralded failure and the error of the output conditional on success are familiar as two separate quantities~\cite{bk}. Once bounds on successive conditional distributions are available, a known product bound controls the joint distribution~\cite[Theorem~2]{art}. Our contribution connects the outcome distribution of a single attempt, before any restart, to the number of attempts and to the distribution of the conclusions after the entire computation. We obtain the tight constant for conditioning on success, which is $1/\max(q,\tilde q)$ for the two success probabilities $q$ and $\tilde q$ in place of $2/p$, allow the actual device to depend on its history, and construct one pair of computations that attains both bounds. Optimizing an error budget has precedents in quantum programming~\cite{hrs,fqsw} and in the minimum-cost allocation of manufacturing tolerances~\cite{speckhart,spotts}. The new feature here is that the attempt error changes both the cost of one attempt and the number of attempts. The chain builds on the welded-tree walk of Childs et al.~\cite{ccdfgs} and on Li~\cite{li}, who used a walk, a measurement, a degree test and repetition to traverse a sequence of trees in a pathfinding construction. Our chain has independent oracles and a link from each exit to the next entrance, which permits a direct reduction from the last tree for every $T$.

\section{Model: rounds, conclusions and checkpoints}\label{sec:2}

This section defines the three elements of a computation with classical checkpoints: the round, the conclusion that is carried from one round to the next, and the restart from the last checkpoint.

\begin{definition}[Round]\label{def:1}
A computation consists of $T$ rounds, each of which is one step of the reasoning. Round $t$ starts from a classical \emph{premise}. It prepares an input state from the premise and applies to it a unitary $U_t$ followed by a measurement channel
\begin{equation}\label{eq:1}
\mathcal M_t(\rho)=\sum_{c\in\mathcal C_t\cup\{\bot\}}\operatorname{tr}(M_{t,c}\,\rho)\,|c\rangle\!\langle c| ,
\end{equation}
where the operators $M_{t,c}$ form a positive operator-valued measure and $\mathcal C_t$ is a finite or countable set of classical values. The outcome $\bot$ is a heralded failure. Every other outcome $c\in\mathcal C_t$ is accepted and is called the \emph{conclusion} of the round. The unitary and the measurement may depend on the premise and on classical random numbers.
\end{definition}

The measurement channel includes any classical processing of the measured values, for example a verification that decides between a conclusion and a heralded failure. Seen from the whole computation, the measurements of rounds $1,\ldots,T-1$ are mid-circuit measurements.

\begin{definition}[Classical checkpoint]\label{def:2}
Let $c_0$ be the input of the computation and $c_t$ the conclusion of round $t$. The conclusions are \emph{sufficient} if, for every $t$, the premise of round $t$ is $c_{t-1}$, so that the input state of round $t$ is a function $\rho_t(c_{t-1})$ of the last conclusion alone. The measurement that ends each round is then a \emph{classical checkpoint}. An attempt of round $t$ resets the qubits, prepares $\rho_t(c_{t-1})$, applies $U_t$ and measures. After a heralded failure the computation restarts from the last checkpoint: the attempt is repeated with the same premise $c_{t-1}$, and rounds $1,\ldots,t-1$ are not repeated.
\end{definition}

Sufficiency is the assumption that makes the restart local: because the next input state is prepared from a classical value, the quantum state need not survive the measurement. It holds in the example of Section~\ref{sec:5}, where the next input state is a computational basis state labeled by a vertex name. It fails when a later round needs the quantum state that the measurement leaves behind.

We use one term for each unit of the computation. A \textbf{round} is a position $t\in\{1,\ldots,T\}$ in the computation. An \textbf{attempt} is one execution of a round, from the reset to the measurement outcome. A \textbf{run} is one complete execution of the computation, which ends with the conclusion of round $T$. The number $N$ of attempts in a run counts every attempt, including the successful ones, and the preparation of the input state is part of an attempt. If an attempt of round $t$ uses $u_t$ gates or queries, its contribution to the expected cost is multiplied by $u_t$.

We compare an ideal and an actual computation. In the \emph{ideal} computation, an attempt of round $t$ with premise $c$ has the outcome distribution
\[
O_t(c'\mid c)=\operatorname{tr}\bigl[M_{t,c'}\,U_t\,\rho_t(c)\,U_t^\dagger\bigr],\qquad c'\in\mathcal C_t\cup\{\bot\},
\]
averaged over the classical random numbers if there are any, and attempts are independent given their premises. In the \emph{actual} computation an imperfect device performs the attempts. The outcome of an actual attempt also lies in $\mathcal C_t\cup\{\bot\}$. However, its distribution $\widetilde O_t(\cdot\mid h)$ can differ from the ideal one and can depend on the entire history $h$ of earlier outcomes, including the heralded failures. Both computations follow the restart rule of Definition~\ref{def:2}. Throughout, $\log$ denotes the logarithm to base two and $\ln$ the natural logarithm.

\section{Restart cost and reliability}\label{sec:3}

We measure the cost of a computation with classical checkpoints by its number of attempts, which includes every restart, and its reliability by the total error of its conclusions. This section bounds both quantities, first for an ideal device and then for an imperfect one.

\subsection{Ideal device}\label{sec:3.1}

For a device without imperfections, the conclusions are those of the ideal computation by definition, so that only the cost is at issue. Let $q_t(c)$ be the probability that an ideal attempt of round $t$ with premise $c$ succeeds, and let $q_t^*>0$ be a lower bound on $q_t(c)$ over all premises $c$ of the round. Conditional on the premise, ideal attempts are independent and have the same outcome distribution.

\begin{proposition}[Number of attempts of the ideal computation]\label{prop:1}
The expected number of attempts of the ideal computation is at most
\begin{equation}\label{eq:2}
\sum_{t=1}^T\frac{1}{q_t^*}.
\end{equation}
Equality holds when every premise of each round has success probability $q_t^*$. Suppose in addition that the preparation and the unitary of a round form a known unitary, that its inverse is available, and that the device can reflect about the subspace on which the measurement succeeds. Then amplitude amplification gives the same distribution of the conclusions with an expected
\begin{equation}\label{eq:3}
O\!\left(\sum_{t=1}^T\frac{1}{\sqrt{q_t^*}}\right)
\end{equation}
applications of the unitaries and their inverses.
\end{proposition}

\begin{proof}
Given the premise $c$, the number of attempts up to the first success is geometric with mean $1/q_t(c)$. Averaging over $c$ and adding the rounds gives~\eqref{eq:2}. For the second claim, amplitude amplification with unknown success probability~\cite[Theorem~3]{bhmt} rotates the state in the plane spanned by its successful and its failed component. It therefore increases the weight of the successful component and preserves that component after normalization, and hence the distribution of the conclusion. Applying it in each round to the input state prepared from the last conclusion gives~\eqref{eq:3}.
\end{proof}

\begin{exampleremark}{Spacing of the checkpoints}
Take twenty rounds with $q=1/2$, and count the cost as the expected number of applied unitaries $U_t$. A checkpoint after every unitary, with a restart of the current round only, costs 40. A single measurement after all twenty unitaries costs $20/q^{20}$, because twenty unitaries in a row succeed with probability $q^{20}$. Measuring after every unitary but restarting from round one after each heralded failure costs $(q^{-20}-1)/(1-q)$, about two million. Intermediate choices merge consecutive rounds into one longer round. If the $j$th merged round contains $L_j$ unitaries and succeeds with probability at least $Q_j^*$, the expected cost is at most
\begin{equation}\label{eq:4}
\sum_j L_j/Q_j^*.
\end{equation}
A checkpoint after every fifth unitary in the same example gives $4\cdot5\cdot2^5=640$. When the measurement and the reset of a checkpoint themselves take time, the best spacing balances that time against the work lost at a failure, as in classical checkpointing~\cite{young,daly}.
\end{exampleremark}

\subsection{Conditioning on success and the attempt error}\label{sec:3.2}

An imperfect device changes the outcome distribution of an attempt. How much a given change matters depends on how often the attempt succeeds, because only successful attempts produce conclusions. Suppose that an ideal attempt succeeds with probability 0.05. If the actual device moves probability 0.01 from one conclusion to another, one fifth of the conclusions change. For this reason the success probability appears in the denominator of the bound on the total error. The following lemma gives the tight form of this statement for quantum states.

\begin{lemma}[Conditioning on success]\label{lem:1}
Let $\rho$ and $\tilde\rho$ be two states with trace distance $D(\rho,\tilde\rho)=\|\rho-\tilde\rho\|_1/2=\delta$. Let $\mathcal S$ be a trace-nonincreasing completely positive map that succeeds on them with probabilities $q=\operatorname{tr}\mathcal S(\rho)>0$ and $\tilde q=\operatorname{tr}\mathcal S(\tilde\rho)>0$. The normalized output states $\rho_s=\mathcal S(\rho)/q$ and $\tilde\rho_s=\mathcal S(\tilde\rho)/\tilde q$ obey
\begin{equation}\label{eq:5}
D(\rho_s,\tilde\rho_s)\le\min\{1,\delta/\max(q,\tilde q)\}.
\end{equation}
The same bound holds for classical distributions with the total variation distance. The coefficient is attained for every $0<\delta\le q\le1$.
\end{lemma}

\begin{proof}
Put $A=\mathcal S(\rho)$ and $B=\mathcal S(\tilde\rho)$. Consider the channel that keeps the output on success and writes one orthogonal symbol on failure. By contractivity in trace norm,
\begin{equation}\label{eq:6}
\|A-B\|_1+|q-\tilde q|\le2\delta.
\end{equation}
The difference of the normalized states, multiplied by $q$, equals $A-B+(1-q/\tilde q)B$, and the trace norm of this operator is at most the left side of~\eqref{eq:6}. Hence $D(\rho_s,\tilde\rho_s)\le\delta/q$. Interchanging the two states gives the same inequality with $\tilde q$. For equality take the classical distributions $(q,0,1-q)$ and $(q-\delta,\delta,1-q)$ on three outcomes, of which the first two are accepted. Exactly a fraction $\delta/q$ of the accepted probability moves.
\end{proof}

We now define the two quantities of the main theorem. Recall that $O_t(\cdot\mid c)$ and $\widetilde O_t(\cdot\mid h)$ are the outcome distributions of an ideal and of an actual attempt of round $t$, on the conclusions and the heralded failure. Let $c(h)$ be the last conclusion in the history $h$. For classical distributions we write $d(P,Q)=\tfrac12\sum_x|P(x)-Q(x)|$ for the total variation distance, the largest difference between the probabilities that $P$ and $Q$ assign to an event. The single-attempt error in round $t$, or attempt error for short, and the lower bound on the success probability are
\begin{equation}\label{eq:7}
\eta_t=\sup_h d\bigl(O_t(\cdot\mid c(h)),\widetilde O_t(\cdot\mid h)\bigr),
\qquad q_t^*=\inf_c q_t(c).
\end{equation}
The supremum ranges over the histories that are reachable in the actual computation, and the infimum over the premises that are reachable in either computation. Any upper bound on $\eta_t$ and any positive lower bound on $q_t^*$ can be used in what follows. If the preparation is the only imperfection, contractivity shows that $\eta_t$ is at most the trace distance between the ideal and the actual prepared state. A measurement that is insensitive to much of that perturbation can give a much smaller $\eta_t$.

Let $C_t$ and $\widetilde C_t$ denote the conclusion of round $t$ in the ideal and in the actual computation, and let $P_{C_1\cdots C_T}$ and $P_{\widetilde C_1\cdots\widetilde C_T}$ be their joint distributions. The total error is
\[
\Delta=d\bigl(P_{C_1\cdots C_T},P_{\widetilde C_1\cdots\widetilde C_T}\bigr).
\]

\begin{theorem}[Restart cost and reliability]\label{thm:1}
Suppose that $\eta_t<q_t^*$ for every round. Then the actual computation terminates almost surely. Its number of attempts $N$ and its total error $\Delta$ satisfy
\begin{equation}\label{eq:8}
\mathbb E N\le\sum_t(q_t^*-\eta_t)^{-1},
\end{equation}
\begin{equation}\label{eq:9}
\Delta\le 1-\prod_t(1-\eta_t/q_t^*).
\end{equation}
The bound~\eqref{eq:9} also holds for the final conclusion $C_T$ alone and for any function of the conclusions. Both bounds are tight: for every admissible choice of the parameters, one pair of an ideal and an actual computation attains~\eqref{eq:8} and~\eqref{eq:9}, the latter even for the final conclusion alone.
\end{theorem}

The same pair of devices thus attains both bounds. The actual device reports only valid conclusions, but selectively rejects one of the conclusions that the ideal device would accept. A single defect of this kind therefore produces the largest slowdown and the largest change of the distribution that the parameters allow.

\begin{proof}
\emph{Number of attempts.} The ideal probability of success is at least $q_t^*$, and the two outcome distributions differ by at most $\eta_t$ on every event. At every history the actual success probability is therefore at least $q_t^*-\eta_t>0$. Consequently the probability that round $t$ needs more than $j$ attempts is at most $(1-q_t^*+\eta_t)^j$, even if successive attempts depend on each other. Summing this tail over $j$ and then summing over the rounds gives~\eqref{eq:8}, and in particular the computation terminates almost surely.

\emph{Total error.} Fix a sequence of conclusions that is common to both computations, and let $c$ be its last element. By Lemma~\ref{lem:1} for classical distributions, the distribution of the conclusion of any successful actual attempt of round $t$ is within $\eta_t/q_t(c)$ of the ideal one. The conclusion of the round comes from the first successful attempt. Its distribution is therefore a mixture over the possible sequences of earlier failures, in which each history is weighted by the probability that the first success occurs there. Since every component of the mixture is within $\eta_t/q_t^*$ of the same ideal distribution, so is the mixture. Hence the two computations can be coupled so that their next conclusions agree with probability at least $1-\eta_t/q_t^*$ whenever their earlier conclusions agree. Multiplying over the rounds gives a lower bound on the probability that all conclusions agree, which proves~\eqref{eq:9}. This last composition is the product bound of~\cite[Theorem~2]{art}.

\emph{Tightness.} Let the conclusions take two values, $a$ and $b$, and let the computation start from $b$. With premise $b$, an ideal attempt of round $t$ returns $a$ with probability $\eta_t$, returns $b$ with probability $q_t^*-\eta_t$, and otherwise fails. With premise $a$, it returns $a$ with probability $q_t^*$ and otherwise fails. The actual device replaces every conclusion $a$ obtained from the premise $b$ by a heralded failure. The actual computation therefore stays at $b$, and each of its attempts succeeds with probability exactly $q_t^*-\eta_t$, so that it attains~\eqref{eq:8}. The ideal computation ends at $b$ precisely when it stayed at $b$ in every round, an event of probability $\prod_t(1-\eta_t/q_t^*)$. Hence the final conclusions alone attain~\eqref{eq:9}.
\end{proof}

Writing $S=\sum_t\eta_t/q_t^*$, the bound~\eqref{eq:9} lies between $1-e^{-S}$ and $\min(1,S)$. For twenty rounds with $\eta_t=0.005$ and $q_t^*=0.5$, the bound on the total error is about 0.18 and the bound on the expected number of attempts is 40.4. With $q_t^*=0.05$ the bound on the total error rises to about 0.88. The same attempt error therefore matters more when successes are rare.

\begin{table*}
\caption{The three readout policies of Example~\ref{ex:2}.}\label{tab:1}
\begin{ruledtabular}
\begin{tabular}{lcccc}
Readout policy & Success probability & Wrong given & Mean attempts & Mean readouts \\
 & per attempt & success & in ten rounds & in ten rounds \\
\hline\rule{0pt}{2.5ex}%
Read once & 0.0678 & 0.1387 & 147.4 & 147.4 \\
Require two matching valid readouts & 0.0482 & 0.0019 & 207.4 & 414.8 \\
Same rule, stop after a first invalid readout & 0.0482 & 0.0019 & 207.4 & 221.5 \\
\end{tabular}
\end{ruledtabular}
\end{table*}
\subsection{Success probability and conditional error measured separately}\label{sec:3.3}

An experiment gives two kinds of information about a round. First, one can count how often an attempt succeeds. Second, among the successful attempts one can check which conclusion was returned. Theorem~\ref{thm:1} uses a single quantity, the attempt error, for both. Using the two quantities separately can give stronger bounds.

\begin{corollary}[Two quantities per round]\label{cor:1}
Let $\tilde q_t(h)$ be the success probability of an actual attempt of round $t$ after the history $h$, and let $P_t(\cdot\mid c)$ and $\widetilde P_t(\cdot\mid h)$ be the ideal and the actual distribution of the conclusion given success. Define
\begin{equation}\label{eq:10}
\begin{gathered}
\tilde q_t^*=\inf_h\tilde q_t(h),\\
e_t=\sup_h d\bigl(P_t(\cdot\mid c(h)),\widetilde P_t(\cdot\mid h)\bigr).
\end{gathered}
\end{equation}
If $\tilde q_t^*>0$ for every round, then $\mathbb E N\le\sum_t1/\tilde q_t^*$ and $\Delta\le1-\prod_t(1-e_t)$. In the setting of Theorem~\ref{thm:1}, $\tilde q_t^*\ge q_t^*-\eta_t$ and $e_t\le\eta_t/q_t^*$.
\end{corollary}

\begin{proof}
The first part of the proof of Theorem~\ref{thm:1} uses only a lower bound on the actual success probability, and the second part uses only the distance between the conditional distributions. The two inequalities of the last sentence were shown in that proof.
\end{proof}

The construction that attains both bounds of Theorem~\ref{thm:1} uses two valid conclusions. The following corollary treats the case of a single correct conclusion.

\begin{corollary}[One correct conclusion]\label{cor:2}
Suppose that an ideal attempt returns a unique correct conclusion with probability $q$ and otherwise fails, and that an actual attempt can also return a wrong conclusion. If the attempt error is at most $\eta<q$ and the actual success probability is $\tilde q$, then for every feasible value $q-\eta\le\tilde q\le\min(1,q+\eta)$ the largest conditional probability of a wrong conclusion is
\[
e_{\max}(\tilde q)=\frac{\eta-\max(q-\tilde q,0)}{\tilde q}.
\]
\end{corollary}

\begin{proof}
Let $w$ be the unconditional probability of a wrong conclusion. The event that the conclusion is wrong gives $w\le\eta$, and the event that it is correct gives $\tilde q-w\ge q-\eta$. The smaller of the two resulting upper bounds on $w$ is attained by assigning the probabilities $\tilde q-w$, $w$ and $1-\tilde q$ to the correct conclusion, the wrong conclusion and the heralded failure. Indeed, for $\tilde q\le q$ exactly $\eta$ leaves the correct conclusion, and for $\tilde q\ge q$ exactly $\eta$ enters the wrong conclusion, so that the total variation distance is $\eta$ in both cases.
\end{proof}

For a concrete reading, suppose that the actual device moves probability $a$ away from the correct conclusion and places probability $w$ on a wrong conclusion. The actual success probability is then $q-a+w$, the attempt error is $\max(a,w)$, and the conditional error is $w/(q-a+w)$. At the smallest feasible success probability, $\tilde q=q-\eta$, every conclusion is correct. At the ideal success probability, $\tilde q=q$, a fraction of up to $\eta/q$ of the conclusions can be wrong. With a single correct conclusion, the largest number of attempts and the largest total error occur at different success probabilities.

\begin{example}[Repeated readout]\label{ex:2}
Encode a bit in two qubits as 01 or 10, so that the strings 00 and 11 herald a failure. An ideal attempt produces the correct bit with probability 0.05 and the string 11 otherwise. Suppose that each measured bit flips independently with probability 0.01. A single flip then turns 11 into a string that is accepted. Because failed preparations are nineteen times as frequent as successful ones, these false successes contribute substantially. Table~\ref{tab:1} compares three readout policies. Under independent readout errors conditional on the prepared string, requiring two matching readouts lowers the probability of at least one wrong conclusion in ten rounds from about 0.78 to 0.019. The device that reads once even finishes sooner than the ideal device, which needs 200 attempts on average, because it accepts failed preparations as conclusions. Its attempt error alone, about 0.018, permits roughly 311 attempts over the ten rounds and a conditional error of 0.36 per round under Theorem~\ref{thm:1}. In contrast, the two measured quantities of Corollary~\ref{cor:1} give the actual values here.
\end{example}

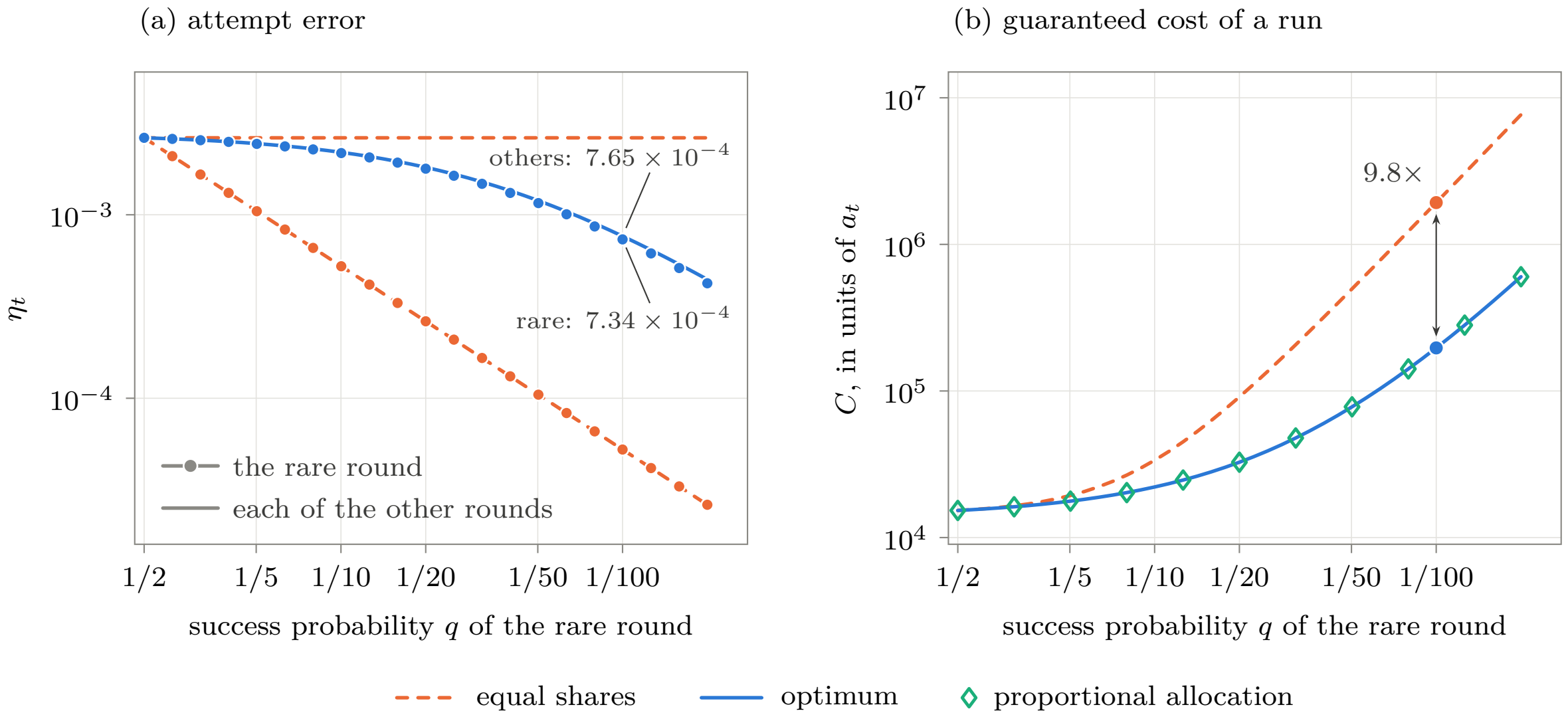
\begin{figure*}
\centering
\begin{tikzpicture}[tollabel/.style={font=\footnotesize, text=tolink, inner sep=2pt, align=left},
                    tolvalue/.style={font=\scriptsize, text=tolink, inner sep=1.5pt}]
\begin{groupplot}[
  group style={group size=2 by 1, horizontal sep=2.0cm},
  width=6.1cm, height=4.7cm, scale only axis,
  xmode=log, ymode=log, x dir=reverse,
  xmin=0.0036, xmax=0.54,
  xtick={0.5,0.2,0.1,0.05,0.02,0.01},
  xticklabels={$1/2$,$1/5$,$1/10$,$1/20$,$1/50$,$1/100$},
  xlabel={success probability $q$ of the rare round},
  xminorticks=false, yminorticks=false,
  tick label style={font=\footnotesize},
  label style={font=\footnotesize},
  title style={font=\footnotesize, at={(0,1)}, anchor=south west, xshift=-2pt, yshift=1pt},
  grid=major, major grid style={tolgrid, line width=0.3pt},
  axis line style={tolaxis, line width=0.4pt},
  tick style={tolaxis, line width=0.4pt}, tick align=outside, tick pos=left,
  major tick length=2.5pt,
  every axis plot/.append style={line width=1pt, line join=round, line cap=round},
  tolmark/.style={mark size=1.7pt, mark repeat=2, mark phase=1,
                  mark options={solid, draw=white, line width=0.5pt, #1}},
]
\nextgroupplot[
  title={(a) attempt error},
  ylabel={$\eta_t$},
  ymin=1.6e-5, ymax=6e-3,
  legend columns=3, legend to name=tollegend,
  legend cell align=left,
  legend style={font=\footnotesize, draw=none, column sep=3pt,
                /tikz/every even column/.append style={column sep=16pt}},
]
\addplot[tolorange, dashed] table[x=q,y=eqother]{\tolerancedata};
\addlegendentry{equal shares}
\addplot[tolblue] table[x=q,y=optother]{\tolerancedata};
\addlegendentry{optimum}
\addlegendimage{tolaqua, only marks, mark=diamond, mark size=2.6pt, mark options={solid, line width=0.9pt}}
\addlegendentry{proportional allocation}
\addplot[tolorange, dashed, mark=*, tolmark={fill=tolorange}, forget plot] table[x=q,y=eqrare]{\tolerancedata};
\addplot[tolblue, only marks, mark=*, tolmark={fill=tolblue}, forget plot] table[x=q,y=optrare]{\tolerancedata};
\draw[tolink, line width=0.4pt, shorten <=2.5pt] (axis cs:0.01,7.64775e-4) -- (axis cs:0.0080,1.70e-3);
\node[tolvalue, anchor=south east] at (axis cs:0.0039,1.66e-3) {others: $7.65\times10^{-4}$};
\draw[tolink, line width=0.4pt, shorten <=2.5pt] (axis cs:0.01,7.34403e-4) -- (axis cs:0.0080,3.3e-4);
\node[tolvalue, anchor=north east] at (axis cs:0.0039,3.45e-4) {rare: $7.34\times10^{-4}$};
\nextgroupplot[
  title={(b) guaranteed cost of a run},
  ylabel={$C$, in units of $a_t$},
  ymin=9e3, ymax=1.5e7,
]
\addplot[tolorange, dashed] table[x=q,y=costeq]{\tolerancedata};
\addplot[tolblue] table[x=q,y=costopt]{\tolerancedata};
\addplot[tolaqua, only marks, mark=diamond, mark size=2.6pt, mark repeat=4, mark phase=1,
         mark options={solid, line width=0.9pt}] table[x=q,y=costprop]{\tolerancedata};
\draw[tolink, line width=0.4pt, {Stealth[length=3pt]}-{Stealth[length=3pt]}, shorten <=3.2pt, shorten >=3.2pt]
  (axis cs:0.01,1.96722e5) -- (axis cs:0.01,1.92784e6)
  node[pos=1, anchor=south east, tollabel, xshift=-1pt, yshift=3pt] {$9.8\times$};
\draw[white, line width=0.5pt, fill=tolblue] (axis cs:0.01,1.96722e5) circle (2.1pt);
\draw[white, line width=0.5pt, fill=tolorange] (axis cs:0.01,1.92784e6) circle (2.1pt);
\end{groupplot}
\coordinate (tolkeya) at ($(group c1r1.south west)+(0.28cm,0.78cm)$);
\coordinate (tolkeyb) at ($(group c1r1.south west)+(0.28cm,0.36cm)$);
\draw[tolaxis, line width=1pt, line cap=round] (tolkeya) -- ++(0.55cm,0);
\draw[white, line width=0.5pt, fill=tolaxis] ($(tolkeya)+(0.275cm,0)$) circle (1.95pt);
\node[tollabel, anchor=west] at ($(tolkeya)+(0.62cm,0)$) {the rare round};
\draw[tolaxis, line width=1pt, line cap=round] (tolkeyb) -- ++(0.55cm,0);
\node[tollabel, anchor=west] at ($(tolkeyb)+(0.62cm,0)$) {each of the other rounds};
\node[anchor=north] at ($(group c1r1.south west)!0.5!(group c2r1.south east)+(0,-1.15cm)$) {\pgfplotslegendfromname{tollegend}};
\end{tikzpicture}
\caption{Optimal attempt errors and guaranteed cost. Nineteen rounds have $q_t=1/2$, and the horizontal axis varies the success probability $q$ of the remaining round. The target error is 0.1, and an attempt of round $t$ costs the same coefficient times $1/\eta_t$ in every round. (a)~Attempt errors. At $q=0.01$ the optimal values are $7.34\times10^{-4}$ in the rare round and $7.65\times10^{-4}$ in each of the other rounds. (b)~Guaranteed cost of a run, Eq.~\eqref{eq:11}. At $q=0.01$ the guaranteed cost of equal shares of the logarithmic error budget is 9.8 times that of the optimum. The explicit proportional allocation closely follows the optimum.}
\label{fig:2}
\end{figure*}
\textbf{A history-dependent device.} Suppose that the first attempt of each round succeeds with probability $1/4$, but that every repeated attempt after a heralded failure succeeds with probability 0.20. Ten rounds then take $10[1+0.75/0.20]=47.5$ attempts on average. A calibration on first attempts alone predicts 40, whereas the worst history gives the valid bound 50. This example shows that the condition ``for every history'' in~\eqref{eq:7} is an experimental assumption with consequences.

\textbf{Estimates from finitely many attempts.} Corollary~\ref{cor:1} uses the smallest success probability and the largest conditional error over all histories of the device. A real experiment samples only finitely many histories. If the device is stationary and its dependence on the history is known to extend back only a fixed number of attempts, the histories can be grouped into contexts. A statistical guarantee then requires joint coverage across all reachable contexts. The success probability is estimated from all attempts in a context. For a unique correct conclusion, the conditional error is estimated from the successful attempts in that context. When successes are rare, this second estimate can therefore remain uncertain even after many attempts.

\section{Optimal allocation of the attempt errors}\label{sec:4}

Theorem~\ref{thm:1} can also be used in the opposite direction. For a given target error it tells a designer which combinations of attempt errors are admissible. How the error budget is divided among the rounds remains free. Since a round can usually be implemented more accurately at a higher cost per attempt, this freedom can be used to minimize the cost.

In this section we write $q_t$ for $q_t^*$. Suppose that implementing round $t$ with attempt error $\eta_t$ costs $g_t(\eta_t)$ per attempt. By~\eqref{eq:8}, the expected cost of a run is at most the guaranteed cost
\begin{equation}\label{eq:11}
C=\sum_t\frac{g_t(\eta_t)}{q_t-\eta_t}.
\end{equation}
For a target error $0<\varepsilon<1$, the bound~\eqref{eq:9} gives $\Delta\le\varepsilon$ if
\begin{equation}\label{eq:12}
\begin{gathered}
\sum_t x_t\le\Lambda,\\
x_t=-\ln(1-\eta_t/q_t),\qquad \Lambda=-\ln(1-\varepsilon).
\end{gathered}
\end{equation}
Here $x_t$ is the share of round $t$ in the error budget on a logarithmic scale, so that equal shares correspond to equal \emph{relative} errors $\eta_t/q_t$. Because one construction attains both bounds of Theorem~\ref{thm:1}, minimizing $C$ subject to~\eqref{eq:12} is a worst-case design problem whose cost and error bounds are attainable.

Figure~\ref{fig:2} shows an example with twenty rounds, the cost $g_t(\eta)=a/\eta$ with a common coefficient, and target error 0.1. One round succeeds one fiftieth as often as each of the other nineteen, with $q_t=1/100$ against $1/2$. Equal shares give this round an attempt error fifty times smaller than theirs. Its optimal attempt error is nevertheless only 4\% smaller, and the guaranteed cost of equal shares is 9.8 times the optimal one. The reason is that a rare success has two effects. It amplifies the error among the conclusions, which calls for a more accurate round. It also makes every improvement of the circuit more expensive, because the improved circuit is executed again in every repeated attempt. The following proposition shows that, for every power-law cost, the two effects cancel to leading order in the target error.

\begin{proposition}[Minimum-cost allocation]\label{prop:2}
Take $g_t(\eta)=a_t\eta^{-\alpha}$ with $a_t,\alpha>0$. For instance, an order-$p$ product formula motivates $\alpha=1/p$. Put $A_t=a_t/q_t^{1+\alpha}$, $w_t=A_t^{1/(1+\alpha)}$, $W=\sum_t w_t$, and $b=1+\alpha/2$.
\begin{enumerate}[label=\textup{\arabic*.},topsep=3pt]
\item In the variables $x_t$, $C=\sum_t A_t\phi(x_t)$, where $\phi(x)=e^x(1-e^{-x})^{-\alpha}$ is strictly convex and minimized at $x=\ln(1+\alpha)$.
\item If the constraint~\eqref{eq:12} is not binding, that is, if the unconstrained minimizer is feasible, then $\eta_t=\alpha q_t/(1+\alpha)$ and the minimum cost is $(1+\alpha)^{1+\alpha}\alpha^{-\alpha}\sum_t A_t$. This is the case for $\Lambda\ge T\ln(1+\alpha)$.
\item If the constraint is binding, the unique optimum uses the full budget. Its cost is at least $L=W^{1+\alpha}/\Lambda^\alpha$, and the explicit proportional allocation $x_t=\Lambda w_t/W$ costs at most $(1-\varepsilon)^{-b}L$.
\item Define $M=T^\alpha\sum_t w_t^{1+\alpha}/W^{1+\alpha}$, which lies between 1 and $T^\alpha$. The ratio of the cost of equal shares to the optimal cost lies between $(1-\varepsilon)^b M$ and $(1-\varepsilon)^{-b/T}M$. For a small target error, $M$ therefore predicts the penalty of equal shares.
\item At a binding optimum there is a common $\lambda>0$ such that
\begin{equation}\label{eq:13}
\lambda\eta_t^{1+\alpha}=a_t\left(\alpha-\frac{\eta_t}{q_t-\eta_t}\right),\qquad
\frac{\eta_t}{q_t-\eta_t}\le\frac{\varepsilon}{1-\varepsilon}.
\end{equation}
Let $\theta=\varepsilon/[\alpha(1-\varepsilon)]$. If $\theta<1$, then for any two rounds $s$ and $t$ the ratio $(\eta_t/\eta_s)\allowbreak(a_s/a_t)^{1/(1+\alpha)}$ lies between $(1-\theta)^{1/(1+\alpha)}$ and its reciprocal. For equal cost coefficients, a round with a smaller success probability has a strictly smaller optimal attempt error.
\end{enumerate}
\end{proposition}

The proof is given in Appendix~\ref{app:A}. The practical rule is $\eta_t\simeq\varepsilon a_t^{1/(1+\alpha)}/W$ for a small target error. Since all success probabilities enter $W$, a single rare round lowers the attempt error that is required in every round. In a \emph{ratio} of two attempt errors this common factor drops out, which is the cancellation seen in Figure~\ref{fig:2}. The penalty of equal shares depends on the instance. For the example of Figure~\ref{fig:2}, where $\alpha=1$, the limiting estimate $M$ of part 4 is 10.6, close to the ratio 9.8 of the guaranteed costs. If instead ten rounds have $q_t=1/2$ and ten have $q_t=1/20$, with the same cost and target error, the ratio is 1.66.

When an exact verification leaves a single possible conclusion, the total error is zero and no target is needed. Part 2 of Proposition~\ref{prop:2} then gives the optimal trade-off between the cost of one attempt and the number of attempts. Appendix~\ref{app:A} also bounds the deviation from the practical rule at a finite target error, and it treats general differentiable cost functions, for which the marginal costs of accuracy approach a common value as the target error decreases, and discrete sets of implementations.

\section{A chain of welded-tree searches}\label{sec:5}

The bounds of Section~\ref{sec:3} hold whether or not the rounds use quantum effects. This section asks whether a quantum advantage within the rounds survives the measurements between them. For this purpose we need a round that is hard for classical algorithms, whose conclusion is easy to verify, and that is easy to restart. The welded-tree problem~\cite{ccdfgs} has these three properties. It is also the counterpart of the detector example of the introduction. In that example two valid conclusions exist, and losing one of them selectively changes which premise the next round receives. In a welded tree the exact verification accepts a single conclusion, the exit. An imprecise walk can then make the computation wait longer, but whenever the computation advances, it carries the correct premise.

\subsection{Welded trees and the chain}\label{sec:5.1}

\begin{definition}[Welded tree]\label{def:3}
Join the leaves of two balanced binary trees of height $n\ge2$ by a uniformly random alternating cycle (Figure~\ref{fig:1}(b)). The roots of the two trees are called the entrance and the exit. They are the only vertices of degree two, and every other vertex has degree three. The $2^{n+2}-2$ vertices receive distinct, uniformly assigned names of $2n$ bits. Each vertex assigns distinct labels from $\{1,2,3\}$ to its incident edges at random. The color of an edge is the pair of its two local labels, with the label at the endpoint in an even column first, so that there are nine possible colors. A column is the set of vertices at a given distance from the entrance. The names and the colors hide the structure of the graph from an algorithm that accesses it only by queries.
\end{definition}

Given a name $a$ and a color $c$, the oracle returns the name of the neighbor of $a$ along the edge of color $c$, if that edge exists. Its reversible implementation is
\begin{equation}\label{eq:14}
O_c|a,b,r\rangle=|a,b\oplus v_c(a),r\oplus f_c(a)\rangle.
\end{equation}
For a valid query $f_c=0$ and $v_c$ is the neighbor, and otherwise $f_c=1$ and $v_c=0$. This convention and the invalid-string convention of~\cite{ccdfgs} simulate one another with two queries. Given the entrance name, nine color queries verify a candidate for the exit: one counts its valid neighbors and checks that it differs from the entrance.

\begin{knownthm}[One welded tree, Childs et al.~\cite{ccdfgs}]\label{thm:A}
\leavevmode
\begin{enumerate}[label=\textup{(\alph*)},topsep=2pt,beginpenalty=10000]
\item The continuous-time quantum walk generated by the adjacency matrix $A$ and started at the entrance remains in the span of the uniform superpositions over the $2n+2$ columns. Adjacent columns are coupled with strength $\sqrt2$, except at the weld, where the coupling is 2. Let $\Delta E$ be the smallest difference between two eigenvalues of $A$ on this span, and let the walk be measured at a time chosen uniformly in $[0,\tau]$. If $\tau\ge4(n+1)/(\theta\,\Delta E)$ for some $0<\theta<1$, the probability of finding the exit exceeds $(1-\theta)/(2n+2)$. Moreover, $\Delta E>2\sqrt2\,\pi^2/[(1+\sqrt2)(n+1)^3]+O(n^{-4})$~\cite[Lemmas~1~and~2]{ccdfgs}. The source states both results for the generator $A/\sqrt2$ and for trees of height $n-1$, which have $2n$ columns. They are converted here to the conventions of Definition~\ref{def:3}.
\item In the classical game the entrance is named zero, and one query lists all colored neighbors of a submitted name. The player wins by submitting the name of the exit. Every classical player that makes at most $2^{n/6}$ queries wins with probability at most $4\cdot2^{-n/6}$ over the instance and the randomness of the player~\cite[Theorem~9]{ccdfgs}.
\end{enumerate}
\end{knownthm}

\begin{definition}[Chain]\label{def:4}
Draw $T$ welded trees $G_1,\ldots,G_T$ independently. A tree query specifies an index $t$, a name and a color, and the oracle of $G_t$ answers it. A link query for $t<T$ returns the entrance name of $G_{t+1}$ exactly when its argument is the exit name of $G_t$ (Figure~\ref{fig:1}(c)) and rejects every other argument. Given the entrance name of $G_1$, the algorithm must return the exit name of $G_T$.
\end{definition}

\begin{figure*}
\centering
\includegraphics[width=\linewidth]{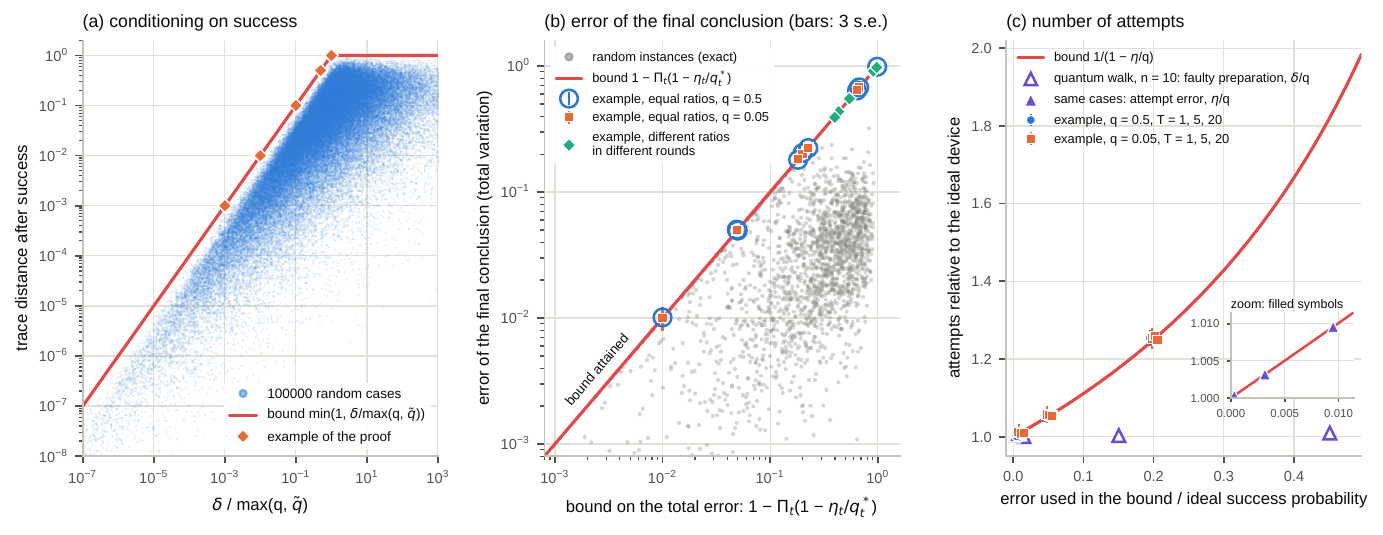}
\caption{From the attempt error to the number of attempts and the error of the conclusions. (a)~100,000 random tests of conditioning on success, with the bound of Lemma~\ref{lem:1} and the classical example that attains it. (b)~Error of the final conclusion against the bound~\eqref{eq:9}, which holds for the final conclusion as well as for the entire sequence. Points on the diagonal attain the bound. (c)~Expected number of attempts relative to the ideal device. For each perturbed quantum walk, the open and the filled symbol have the same number of attempts. Their horizontal coordinates use, respectively, the probability of a faulty preparation and the attempt error. The inset resolves the filled symbols.}
\label{fig:3}
\end{figure*}
\subsection{Quantum algorithm and classical query bound}\label{sec:5.2}

Round $t$ of the quantum algorithm searches the tree $G_t$. Its premise is the entrance name $e$ of $G_t$, which is the conclusion of round $t-1$, or the supplied name for $t=1$. The algorithm stores only this name and the index $t$ between rounds. An attempt of round $t$ proceeds as follows.
\begin{enumerate}[label=\textup{\arabic*.}]
\item Reset the quantum registers and prepare the basis state labeled by $e$.
\item Choose a time $s$ uniformly in $[0,\tau]$, independently of earlier attempts, and evolve the walk approximately for that time.
\item Measure the name register to obtain a candidate vertex name $v$.
\item For $t<T$, submit $v$ to the link query. If the query returns a name, that name is the conclusion of the round. For $t=T$, verify that $v$ has degree two and that $v\ne e$, and take $v$ as the conclusion if both hold. In every other case the attempt is a heralded failure, and it is repeated from $e$.
\end{enumerate}

An imperfect walk may place too little amplitude on the exit. The link query nevertheless verifies the measured name exactly. Errors in the walk therefore cost attempts, while every conclusion remains correct.

\begin{theorem}[A chain with the classical hardness of one tree]\label{thm:2}
Let $\tau\ge1$, let $q$ be the probability that the ideal walk, measured at a uniformly random time in $[0,\tau]$, is found at the exit, and let $0<\eta<q$. For every chain the quantum algorithm terminates almost surely and returns the exit name of $G_T$. Its expected number of attempts is at most $T/(q-\eta)$, and each attempt uses at most $18\lceil117\tau^2/\eta\rceil+9$ queries. It uses $4n+\lceil\log T\rceil+6$ qubits, excluding the workspace of the oracle: the $4n+6$ qubits of the walk, which are reset and reused in every round, and $\lceil\log T\rceil$ qubits for the index of the tree in the queries. It stores $2n+\lceil\log T\rceil$ classical bits between rounds. Timing and control are classical. With $\tau=n^4$ and $\eta=1/(8n)$, the algorithm uses at most $8nT$ expected attempts and $O(Tn^{10})$ expected queries for sufficiently large $n$. In contrast, every classical algorithm that makes $k$ queries in total, with $k+1\le2^{n/6}$, returns the exit name of $G_T$ with probability at most $4\cdot2^{-n/6}$ over the random chain, for every $T$.
\end{theorem}

The quantum part of the proof rests on two facts. First, a conclusion is always the true entrance name of the next tree, so that sufficiency holds exactly. Second, an approximate walk finds the exit with probability at least $q-\eta$, so that Theorem~\ref{thm:1} applies with an attempt error of at most $\eta$. The classical part embeds an unknown single tree as the last tree of a chain and simulates all earlier trees locally. A classical algorithm for the chain would therefore solve that single tree with the same probability. Appendix~\ref{app:B} gives the circuit and both parts of the proof.

\begin{remark}[Dependence on the algorithm for one tree]\label{rem:2}
An algorithm for one tree that uses $m$ queries and succeeds with probability at least $q$ gives at most $T(m+9)/q$ expected queries for the chain. The large exponent in Theorem~\ref{thm:2} comes from a first-order product formula. Related oracle models admit $O(n)$ bounded-error queries~\cite{jz} and a deterministic ideal algorithm with $O(n^{1.5}\log n)$ queries~\cite{lll}. If such an algorithm is exact in the ideal case, an attempt error $\eta$ increases the guaranteed cost by a factor of at most $1/(1-\eta)$ under exact verification.
\end{remark}

\begin{figure*}
\centering
\includegraphics[width=\linewidth]{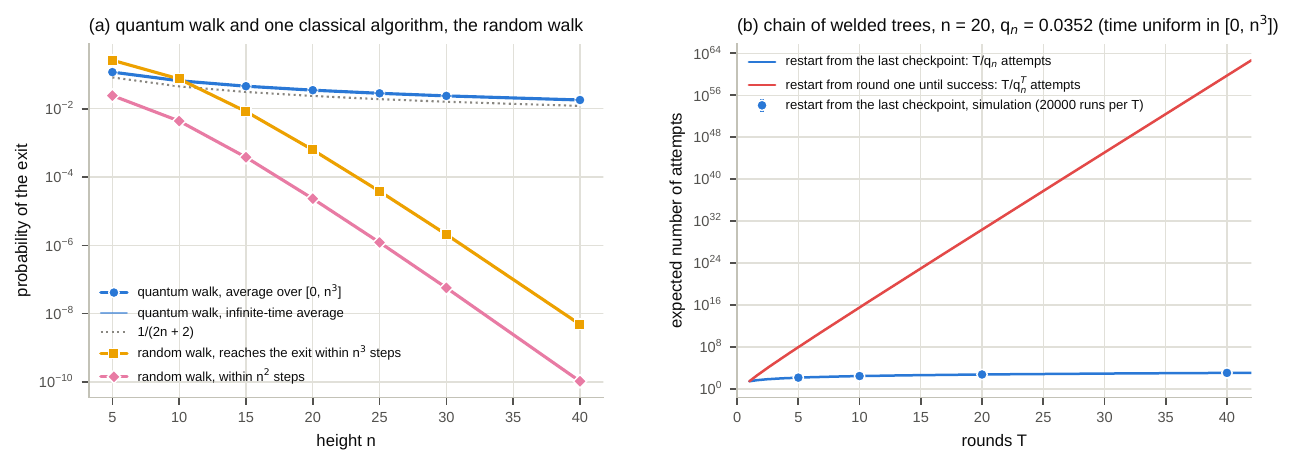}
\caption{From one welded tree to the chain. (a)~Exit probability of the walk averaged over a finite and over an infinite time, the analytic lower bound $1/(2n+2)$ for an infinite time, and the probabilities that a classical random walk reaches the exit. The finite-time average shown uses $[0,n^3]$, whereas Theorem~\ref{thm:2} uses $[0,n^4]$. (b)~Expected number of attempts for the chain when the computation restarts from the last checkpoint, and when it restarts from round one until all rounds succeed.}
\label{fig:4}
\end{figure*}
\subsection{Scope of the query separation}\label{sec:5.3}

The chain inherits the classical query hardness of its last tree, relative to the oracle, for every $T$. Theorem~\ref{thm:A}\textup{(b)} is the original bound. A later note analyzes the same game more completely and bounds the success probability by $O(n2^{-n/3})$ for at most $2^{n/3}$ queries~\cite{fz}. The reduction of Appendix~\ref{app:B} only relabels and forwards queries, so that it transfers that bound to the chain in the same way. The result does not give a classical direct-product lower bound that grows with $T$. It also does not give a method for finding a sufficient conclusion, because here the link query supplies it. Theorem~\ref{thm:2} therefore shows what a device can do with a verifiable intermediate conclusion, and it leaves open how such a conclusion is found.

The local restart matters for the cost. As a reference, consider the protocol that executes all $T$ rounds, verifies only at the end and restarts from round one until all rounds succeed. If each round succeeds with probability $q$, this protocol needs $T/q^T$ expected attempts, whereas restarting from the last checkpoint needs $T/q$. At $n=T=20$, the simulated walk measured at a random time has $q\approx0.035$, which gives about $2\times10^{30}$ against 570. At the time of the largest exit probability, $s=15.95$, the walk has $q\approx0.40$, which gives about $1.6\times10^9$ against 50. These comparisons concern the two stated protocols, which coincide when an ideal round succeeds with certainty. The reset allows the same qubits to serve every round. In contrast, an implementation that keeps a coherent history can require of order $nT$ qubits, and uncomputation trades this space for time~\cite{bennett}. Coherent methods such as variable-time amplitude amplification~\cite{ambainis} address the other case, in which information remains quantum between rounds. There are also restrictions within one round. For the welded-tree problem, a hybrid algorithm that alternates quantum circuits of polylogarithmic depth with polynomial-time classical computation succeeds with a probability that is exponentially small in $n$~\cite[Theorems~1.4~and~5.1]{cm}. The coherent evolution within a round of the chain can therefore not be reduced to polylogarithmic depth. Finally, a round concludes with the name of the exit. Producing a list of adjacent vertices from the entrance to the exit is a different task, which is hard for quantum algorithms as well~\cite{ccg,carolan}. A quantum algorithm with $k\ge1$ queries solves it on one tree with probability $O(k/2^{n/3}+nk^3/2^n)$~\cite[Theorem~1.1, with the formal statement in Theorem~4.1]{carolan}. A short conclusion can therefore contain the exit name even when producing the path to it is hard. We use these single-tree results in their original oracle settings.

\section{Numerical results}\label{sec:6}

The statements of the preceding sections are theorems. The simulations summarized here show the size of the effects in concrete instances and check the bounds numerically. All of them are classical simulations, and Appendix~\ref{app:C} gives the procedures and further comparisons.

We first compared two ways of bounding the expected number of attempts of the same noisy quantum walk (Figure~\ref{fig:3}(c)). In a tree of height ten, the ideal walk measured at a random time finds the exit with probability 0.0665, so that one round takes 15.03 attempts on average. Suppose that with probability 0.03 the preparation starts the walk in a random column state. Using this probability as the attempt error gives a bound of 27.38 attempts. However, a wrongly prepared walk still reaches the exit with about two thirds of the ideal probability, so that the outcome distribution of an attempt changes by only about 0.0006. Inserting that value gives 15.18 attempts, which is the actual expectation. Every run returns the correct exit. The difference between the two bounds therefore comes entirely from the quantity that is characterized, which is the prepared state in the first case and the measurement outcome in the second.

The other experiments agree with the statements that they test. In 100,000 random tests, conditioning on success respects the bound of Lemma~\ref{lem:1}, and the example of its proof attains it (Figure~\ref{fig:3}(a)). In 2,000 random computations, the exact error of the final conclusion respects the bound~\eqref{eq:9} (Figure~\ref{fig:3}(b)), and the exact expected number of attempts respects the bound~\eqref{eq:8}. In 1,500 further computations on history-dependent devices, the exact number of attempts and the exact total error, computed from the joint distribution of all conclusions, respect both bounds (Appendix~\ref{app:C}). At $q=1/2$ and $T=20$, the observed means are 39.99 applied unitaries with a checkpoint after every unitary and 640.4 with a checkpoint after every fifth unitary, against the predictions 40 and 640 of Example~\ref{ex:1}. Across 200 random instances, numerical optimization agrees with the stationary solution of Proposition~\ref{prop:2}. For the example of Figure~\ref{fig:2}, the explicit proportional allocation follows the optimum closely, whereas the guaranteed cost of equal shares is 9.8 times the optimal one.

Figure~\ref{fig:4} shows the walk on one welded tree and the cost of the chain. At heights 5, 20 and 40, the walk measured at a uniform time in $[0,n^3]$ finds the exit with probabilities 0.119, 0.0352 and 0.0182. For comparison, the simple classical random walk reaches the exit within $n^3$ steps with probabilities 0.27, $6.3\times10^{-4}$ and $4.8\times10^{-9}$ (Figure~\ref{fig:4}(a)). This experiment concerns one particular classical algorithm. The general classical lower bound is Theorem~\ref{thm:A}\textup{(b)}. For the chain at height twenty, the predicted mean for twenty rounds is 567.92 attempts, and the sample mean over 20,000 runs is 567.35 (Figure~\ref{fig:4}(b)). A separate implementation on small instances includes the complete names, colors, links and validity flags. In this implementation a deliberately coarse product formula lowered the success probabilities from 0.241 to between 0.181 and 0.225 in the three rounds. A run took 15.32 attempts on average, and every conclusion was correct.

\section{Discussion}\label{sec:7}

For a device, the results identify what has to be built and what has to be measured. The number of qubits and the coherence time are those of the most demanding round, because the qubits are reset at every checkpoint and no quantum state is carried from one round to the next. The characterization concerns one round at a time. The success probability of an attempt controls the number of attempts, and the distribution of the conclusion given success determines which premises later rounds receive. Both have to be measured also on the attempts that follow a heralded failure. For the design of reasoning systems, the results single out two properties of an intermediate conclusion. The first is sufficiency: a conclusion can serve as a classical checkpoint only if it contains everything that the later rounds need. The second is verifiability. When a conclusion can be verified exactly, as the exit of a welded tree can, an imperfect round costs additional attempts and every conclusion remains correct. When a verification is unavailable or incomplete, an outcome-dependent loss changes the distribution of the conclusions although each of them is valid, and the attempt error has to be controlled. Unless the measurement and the reset are themselves costly, a checkpoint is worth placing wherever a short, sufficient and verifiable conclusion exists.

These statements rest on assumptions that limit their scope. In the welded-tree chain the oracle supplies each conclusion together with its verification, and the separation is a statement about queries that inherits the hardness of a single tree. Sufficiency is also a real restriction. If the conclusion does not determine the next input state, a heralded failure cannot be repaired by restarting one round. An example is the search for an item that passes $T$ independent unstructured tests. An item that one test rejects is rejected again when the test is repeated. Finding an item that passes all tests is therefore an unstructured search, and by the hybrid argument of~\cite{bbbv} the number of quantum queries grows at least as the inverse square root of the fraction of such items. Finally, all numerical results are classical simulations, and we claim no quantum advantage for a practical reasoning task.

Several directions follow. An experiment can test the bounds directly: one would first estimate the success probability and the conditional error of each round, including the attempts that follow a heralded failure, and then compare the predicted number of attempts and total error with those of subsequent runs. The theory can be extended to the intermediate case in which part of the state stays quantum across a checkpoint, where a failed measurement can disturb the state that the restart needs. Another extension concerns the minimum coherent evolution between successive checkpoints, which the depth restrictions of~\cite{cm} show to be a resource in its own right. More broadly, a physical theory of reasoning on quantum devices would relate the length of the reasoning, the information carried between its steps and the accuracy of each step to the qubits, the coherence time and the number of attempts that a device must provide.

The open question that we consider most important is how it can be established that a conclusion contains enough information to continue. In the welded-tree chain, sufficiency can be checked directly: the verified conclusion specifies the state from which the next search starts. A reasoning system that constructs its own intermediate conclusions faces an additional problem. It must determine which information can be discarded while preserving the inferences that remain to be made.

\textbf{Code and data.} The numerical scripts and stored results are available from the authors on request.

\textbf{Use of AI tools.} Claude (Anthropic) and ChatGPT (OpenAI) were used to assist in writing the paper and the code.

\appendix
\section{Proof of \texorpdfstring{Proposition~\ref{prop:2}}{Proposition 2} and two extensions}\label{app:A}

Changing variables to $\eta_t=q_t(1-e^{-x_t})$ gives the separable cost of part 1. The first two derivatives of $\ln\phi$ are $1-\alpha/(e^x-1)$ and $\alpha e^x/(e^x-1)^2>0$. Hence $\phi$ is strictly convex, and its minimum is at $x=\ln(1+\alpha)$. Substituting this value gives part 2.

Now let the constraint be binding. The cost diverges if any $x_t$ tends to zero, so that a unique minimum exists in the positive orthant. No coordinate of the minimizer can exceed the unconstrained minimizer, since lowering that coordinate would reduce both the cost and the use of the budget. If the budget were not used in full, at least one coordinate could be increased toward its unconstrained minimizer, which would lower the cost. Hence the constraint holds with equality. For the lower bound, $\phi(x)\ge x^{-\alpha}$ and Hölder's inequality give
\[
W\le\left(\sum_t A_t x_t^{-\alpha}\right)^{1/(1+\alpha)}
       \left(\sum_t x_t\right)^{\alpha/(1+\alpha)} .
\]
For the upper bound, $2\sinh(x/2)\ge x$ yields $\phi(x)\le x^{-\alpha}e^{bx}$ with $b=1+\alpha/2$. The proportional choice $x_t=\Lambda w_t/W$ gives $\sum_t A_t x_t^{-\alpha}=L$ and $e^{bx_t}\le e^{b\Lambda}$, which proves part 3. Equal shares cost $\phi(\Lambda/T)\sum_t w_t^{1+\alpha}$. Dividing the same two estimates by the corresponding bounds for the optimum gives part 4. Convexity of the power function and $\sum_t w_t^{1+\alpha}\le W^{1+\alpha}$ yield $1\le M\le T^\alpha$.

At the binding optimum all $A_t\phi'(x_t)$ equal $-\lambda$. Set $v_t=e^{x_t}-1=\eta_t/(q_t-\eta_t)$. Differentiation gives $A_t\phi'(x_t)=a_t\eta_t^{-(1+\alpha)}(v_t-\alpha)$. Since at least one coordinate lies below the unconstrained minimizer, $\lambda>0$. Moreover $v_t\le e^\Lambda-1=\varepsilon/(1-\varepsilon)$. Taking the ratio of~\eqref{eq:13} for two rounds proves the first statement of part 5. For the second statement, let $a_t=a_s$ and $q_t<q_s$. The hypothesis $\eta_t\ge\eta_s$ would imply $v_t>v_s$, which contradicts~\eqref{eq:13}.

\textbf{The practical rule at a finite target error.} The practical rule of Section~\ref{sec:4} is $\eta_t\simeq\varepsilon a_t^{1/(1+\alpha)}/W$ for a small target error. The following estimate holds at a finite target error. Set $\nu=1/(1+\alpha)$ and $\kappa=(\alpha/\lambda)^\nu$. For $\theta<1$, $(1-\theta)^\nu\kappa a_t^\nu\le\eta_t\le\kappa a_t^\nu$. Because $\eta_t/q_t\le x_t\le(\eta_t/q_t)/(1-\varepsilon)$, summing over the rounds and eliminating $\kappa$ gives
\[
(1-\varepsilon)(1-\theta)^\nu\le
\frac{\eta_t W}{\Lambda a_t^\nu}\le(1-\theta)^{-\nu}.
\]
Here $\Lambda=\varepsilon+O(\varepsilon^2)$.

\textbf{General cost functions and discrete implementations.} For a general differentiable cost function, an interior binding optimum obeys $-g_t'(\eta_t)=\lambda+g_t(\eta_t)/(q_t-\eta_t)$. If the elasticity $-\eta g_t'(\eta)/g_t(\eta)$ is bounded below by $\beta>0$, the last term is at most the fraction $\varepsilon/[\beta(1-\varepsilon)]$ of the left side, so that the marginal costs of accuracy approach a common value as the target error decreases. Indeed, differentiating~\eqref{eq:11} under the active constraint~\eqref{eq:12} gives this condition. The correction $g_t/(q_t-\eta_t)$, as a fraction of $-g_t'$, equals $v_t/[-\eta_tg_t'/g_t]$, which yields the stated bound in terms of the elasticity.

If each round offers a discrete set of implementations $m$, one selects one per round to minimize $\sum_t g_t(m_t)/\tilde q_t^*(m_t)$ subject to $\sum_t-\ln[1-e_t(m_t)]\le\Lambda$, which is a multiple-choice knapsack problem. The readout policies of Example~\ref{ex:2} illustrate the data of this problem.

\section{The circuit for one round and the reduction for the chain}\label{app:B}

\begin{lemma}[Implementing the walk]\label{lem:2}
Define $X|a,b,0\rangle=|b,a,0\rangle$ and $X|a,b,1\rangle=0$. Set $H_c=O_cXO_c$ and $H=\sum_c H_c$, and let $\mathcal N$ be the span of the states $|a,0,0\rangle$ for vertex names $a$. For every name $e$ of a vertex $u$,
\begin{equation}\label{eq:15}
e^{-iHt}|e,0,0\rangle=\sum_w(e^{-iAt})_{w,u}|\mathrm{name}(w),0,0\rangle.
\end{equation}
For an integer $r\ge\max(1,9t)$, a circuit with $18r$ queries, one additional ancilla and $O(nr)$ other gates stays in $\mathcal N$ and approximates this vector within $117t^2/r$ in norm.
\end{lemma}

\begin{proof}
For a valid edge, the first query writes the neighbor, the swap exchanges the two names, and the second query uncomputes the original name. An invalid query raises the validity flag, on which $X$ vanishes. Each $H_c$ therefore acts on $\mathcal N$ as the adjacency matrix of the matching formed by the edges of its color, and their sum is $A$ there. Each term is Hermitian and has norm at most one.

Exponentiating one color term uses $O_c e^{-iXs}O_c$. To implement the middle operation, change each pair of corresponding qubits of the two name registers to the Bell basis. A swap has eigenvalue $-1$ on the singlet and $+1$ on the three triplets, and a CNOT followed by a Hadamard maps the singlet to 11. Compute the parity of the number of singlet pairs into an ancilla with one Toffoli gate per pair. Conditional on a zero validity flag, apply the phase $e^{-is}$ for even parity and $e^{is}$ for odd parity. Then undo the parity computation and the basis changes. The entire operation costs $O(n)$ gates and restores the ancilla.

For $m$ terms of norm at most one and $ms\le1$, the exact exponential and its first-order product agree through linear order in $s$. In each series, the sum of the norms at degree $j$ is at most $(ms)^j/j!$. The difference after one step of the product formula is therefore at most $2(e-2)(ms)^2$. Summing over $r$ steps with $m=9$ and $s=t/r$ bounds the total by $2(e-2)(9t)^2/r\le117t^2/r$. Each step uses two queries per color and preserves $\mathcal N$.
\end{proof}

\begin{proof}[Quantum part of Theorem~\ref{thm:2}]
Use $r=\lceil117\tau^2/\eta\rceil$ steps of the product formula at every sampled time. Because the trace distance of two pure states is at most the norm of their difference, the probability of finding the exit decreases by at most $\eta$, also after averaging over the time. The link query accepts exactly the exit name of the current tree. In round $T$, invalid strings have degree zero and the entrance is excluded explicitly, so that the exact degree test accepts only the exit. By induction, the conclusion is correct in every round. Since $q-\eta>0$, Theorem~\ref{thm:1} gives the stated bound on the number of attempts and the termination. Counting two registers of $2n$ qubits, one flag qubit, one ancilla, four color qubits and the index of the tree gives the stated number of qubits. It remains to bound $q$ for $\tau=n^4$. By the lower bound on $\Delta E$ in Theorem~\ref{thm:A}\textup{(a)}, the threshold $4(n+1)/(\theta\,\Delta E)$ is at most $0.346\,(n+1)^4[1+O(1/n)]/\theta$. For $\theta=2/5$ this is $0.865\,(n+1)^4[1+O(1/n)]$, which is smaller than $n^4$ for sufficiently large $n$. The interval $[0,n^4]$ is then admissible, and $q>3/[10(n+1)]>1/(4n)$. For the heights $2\le n\le120$, a direct calculation gives $q\ge1.29/(2n+2)$, which also exceeds $1/(4n)$ (Appendix~\ref{app:C}). The choice $\eta=1/(8n)$ then permits at most $8nT$ expected attempts and $18\cdot936n^9+9$ queries per attempt.
\end{proof}

\textbf{Discrete times.} Theorem~\ref{thm:2} samples the time of the walk from a continuous interval. A discrete grid of times suffices. For $J$ times $j\tau/J$, $1\le j\le J$, the discrete and the continuous average of the exit probability differ by at most $3\tau/J$. Indeed, the exit probability has a derivative bounded by $2\|A\|\le6$, and one integrates the distance from the right endpoint of each interval. A grid with $J\ge3\tau/\eta'$ therefore leaves a success probability of at least $q-\eta-\eta'$. An approximate synthesis of the phase gates adds its accumulated error to this budget. As long as this lower bound stays positive and the verification is exact, the output remains correct. The number of queries per attempt is unchanged.

\begin{proof}[Classical part]
Embed the single unknown tree as the last tree of a chain. Sample the other $T-1$ trees and answer all their queries locally, returning the supplied entrance name of the unknown tree at the last link. Forward the queries about the last tree to the unknown oracle. For $T=1$ use the supplied entrance directly. The simulated chain has exactly the required distribution, at most $k$ queries are forwarded, and the success probability is unchanged.

It remains to match the conventions of Theorem~\ref{thm:A}. In its game with the entrance named zero, choose a uniform string $\rho$, and let $\pi$ be the permutation that transposes $\rho$ and zero. Give $\rho$ to the simulated algorithm as the entrance name. For a query about $a$, submit $\pi(a)$ and translate the relevant colored neighbor back with $\pi$. Submit the translated final output as one last query. The algorithm sees uniform distinct names, because any assignment fixes $\rho$ as the new entrance name and corresponds to exactly one original assignment with zero at the entrance. The player therefore wins with the success probability of the algorithm and uses at most $k+1$ queries. Theorem~\ref{thm:A}\textup{(b)} gives the stated bound.
\end{proof}

\section{Numerical procedures and results}\label{app:C}

\textbf{Procedure.} The numerical study specified its comparisons, with thresholds, in written briefs. The three experiments reported in this appendix comprise 17 comparisons. Fourteen were specified before any calculation was carried out, and three consistency checks of the bounds of Theorem~\ref{thm:1} were added after the first results. All 17 passed. The same study contained ten further comparisons on topics outside the scope of this paper, and these also passed. Statistical comparisons used a threshold of three standard errors, and the largest observed deviation was 2.4 standard errors. The calculations used double precision, fixed seeds, and matrix exponentials or eigendecompositions where feasible. Two further scripts checked the implementation with the complete oracle and the calculations on history dependence, readout and allocation. They had no thresholds fixed in advance.

\textbf{Bounds of Section~\ref{sec:3}.} For the spacing of the checkpoints, 20,000 runs per setting gave a mean number of attempts that agreed with $T/q$ in eight settings with a checkpoint after every unitary. With a checkpoint after every $L$ unitaries, the mean number of applied unitaries agreed with $T/q^L$ whenever $T$ is a multiple of $L$. The experiment on Lemma~\ref{lem:1} (Figure~\ref{fig:3}(a)) sampled 100,000 pairs of states of dimensions two to five and success maps with one to three Kraus operators. The largest ratio of the distance after success to the bound~\eqref{eq:5} was 0.92, and the three-outcome example of the proof attained the bound to numerical precision. In eighteen settings each, an outcome-dependent loss reproduced the bound~\eqref{eq:8} on the number of attempts, and wrong conclusions reproduced the bound~\eqref{eq:9} on the total error, for equal ratios $\eta_t/q_t^*$. Six further settings used ratios that differ between the rounds, over five or twenty rounds. For five rounds that alternate between the ratios 0.02 and 0.2, the observed error of the final conclusion was 0.392, the product bound~\eqref{eq:9} is 0.398, and the additive bound $\sum_t\eta_t/q_t^*$ is 0.46. All six comparisons were within 2.4 standard errors. The 2,000 random computations of Figure~\ref{fig:3}(b) have up to seven rounds and five conclusions. The product bound improved on the additive bound by up to 0.34, and it was attained in 167 instances with a single round.

\textbf{Faulty preparation of the walk.} In the quantum example of Section~\ref{sec:6}, the faulty preparation chooses one of 22 orthogonal column states uniformly. For a probability $\delta$ of a faulty preparation, the trace distance of the prepared state from the ideal one is $21\delta/22$. Averaging over a complete basis of the column space gives the exit probability $1/22$ for the faulty component, hence $\tilde q=(1-\delta)q+\delta/22$. Since the test accepts only the exit, the attempt error is $|q-\tilde q|\approx0.021\delta$. For $\delta=0.001$, 0.01 and 0.03, using the conservative value $\delta$ as the attempt error gives the bounds 15.26, 17.69 and 27.38 attempts, whereas using the attempt error itself gives the exact means 15.04, 15.08 and 15.18. The conclusion is the same in all cases.

\textbf{The walk on one welded tree.} Column symmetry reduces the dynamics on the vertices to the $2n+2$ column coordinates. On 120 complete graphs of heights two to seven, the exit probabilities of the complete and of the reduced dynamics agreed to $3\times10^{-14}$. For times up to $8n$, the largest exit probability at height twenty is 0.403, at the time 15.95. To compute the success probability of a measurement at a random time, we diagonalize the reduced adjacency matrix. Its eigenvalues are simple, and exchanging the two trees leaves the matrix invariant. An eigenvector $\varphi_k$ therefore has equal absolute amplitudes at the two roots. Since averaging over time eliminates the cross terms, the exit probability averaged over an infinite time is $\sum_k|\varphi_k(\mathrm{entrance})|^4\ge1/(2n+2)$ by the Cauchy--Schwarz inequality~\cite{ccdfgs}. It ranges from $1.43/(2n+2)$ to $1.50/(2n+2)$ for $5\le n\le320$, and at $n=20$ it is 0.0352. For the tested heights $n\ge10$, the average over $[0,n^3]$ differs from the infinite-time value by at most 0.14\%. The average over $[0,n^4]$, which Theorem~\ref{thm:2} uses, ranges from $1.29/(2n+2)$ to $1.50/(2n+2)$ for $2\le n\le120$, with the smallest coefficient 1.298 at $n=2$. Between heights 15 and 40, the probability that the classical random walk reaches the exit within $n^3$ steps decreases by about 0.83 in base-two logarithm per unit of height.

\textbf{The chain and the complete oracle.} At height twenty, with the time uniform in $[0,n^3]$, the simulated mean numbers of attempts over 20,000 runs were 141.75, 283.74, 567.35 and 1135.75 for 5, 10, 20 and 40 rounds, against the predictions $T/q$ of 141.98, 283.96, 567.92 and 1135.85. A separate implementation constructed every name, color, validity flag and link for heights two to four. On the states $|a,0,0\rangle$, the Hamiltonian of the circuit reproduced the adjacency matrix exactly for vertex names $a$ and gave zero for invalid names. An exhaustive test over all bit strings accepted the exit alone. At $n=2$ and $T=3$, a product formula with six steps and sixteen grid times in $[0,4]$ produced distributions of the measured string at total variation distances between 0.13 and 0.16 from the ideal distribution. The actual success probabilities in the three rounds were 0.225, 0.186 and 0.181, against the ideal value 0.241. Over 20,000 runs the mean of $15.32\pm0.06$ attempts matched $\sum_t1/\tilde q_t=15.32$. Using the distance between the distributions of the entire measured string as the attempt error gives the weaker bound of 32.7 attempts. All conclusions were correct. In sixty cases of the time grid, at heights two to twelve, the integration error was at most 0.04 times the bound $3\tau/J$ of Appendix~\ref{app:B}.

\textbf{History dependence and allocation.} The second check script used simulations of 40,000 runs where sampling was needed, and these comparisons agreed with the exact values within 2.3 standard errors.
\begin{itemize}
\item \textbf{Dependence on the history.} In 1,500 exact examples with two to four rounds and two or three conclusions, the device could depend on the last conclusion, on the one before it, and on whether the previous attempt failed. The exact total error was computed from the joint distribution of all conclusions. The largest ratios of the exact number of attempts and of the exact total error to their bounds were 0.997 and 0.80 for Corollary~\ref{cor:1}, and 0.98 and 0.63 for Theorem~\ref{thm:1}. Using the success probability and the conditional error separately, as in Corollary~\ref{cor:1}, improved the bounds of Theorem~\ref{thm:1} by median factors of 1.15 for the number of attempts and 1.59 for the total error. In a variant in which a repeated attempt after a heralded failure returns a wrong conclusion with probability 0.02, a run contains a wrong conclusion with probability 0.46, against a bound of 0.57. First attempts alone show no error.
\item \textbf{Two allocation examples.} In this item and in the next two, every cost is a guaranteed cost in the sense of~\eqref{eq:11}. In the example of Section~\ref{sec:4} with ten rounds of $q_t=1/2$ and ten of $q_t=1/20$, the lower bound, the optimum and the cost of equal shares were $4.594\times10^5,\ 4.655\times10^5,\ 7.730\times10^5$. The optimal attempt errors were $4.79\times10^{-4}$ and $4.77\times10^{-4}$, and equal shares gave $2.6\times10^{-3}$ and $2.6\times10^{-4}$. For the example of Figure~\ref{fig:2}, with nineteen rounds of $q_t=1/2$ and one rare round of $q_t=1/100$, the three costs were $1.808\times10^5,\ 1.967\times10^5,\ 1.928\times10^6$, and equal shares gave $2.6\times10^{-3}$ and $5.3\times10^{-5}$. The optimal ratio of the attempt error of the rare round to that of the other rounds was 0.960, against a guaranteed minimum of 0.943. Costs are in units of the common coefficient.
\item \textbf{Checks of optimality.} In 200 random instances with 2 to 24 rounds, $\alpha$ from 0.25 to 2 and target errors from 0.01 to 0.3, neither a general-purpose solver nor random feasible choices improved on the stationary solution. The explicit proportional allocation cost at most 1.026 times the optimum, and equal shares up to 22.2 times. In 150 binding cases~\eqref{eq:13} held to a relative $10^{-9}$, and all 140 with $\theta<1$ respected the bounds on the ratio and the first-order bounds. Twenty instances with $g_t=a_t/\eta+b_t/\sqrt\eta$ satisfied the marginal-cost comparison with $\beta=1/2$, and random feasible choices did not improve on the stationary solution.
\item \textbf{Parameter sweep and cost check.} The table underlying Figure~\ref{fig:2} sampled 41 success probabilities of the rare round from $1/2$ to $1/200$. Equal shares cost between 1 and 12.7 times the optimum. The proportional allocation exceeded the optimum by at most three parts per million, and the ratio of the optimal attempt error of the rare round to that of the other rounds stayed above 0.953. For the chain at height twenty, with a cost per attempt inversely proportional to the attempt error and with exact verification, the optimum was $\eta=q/2$. At either $0.1q$ or $0.9q$ the cost was about 2.8 times higher.
\end{itemize}


\end{document}